\documentclass{article}
\usepackage{jheppub}
\usepackage[fontsize=11pt]{fontsize}
\hypersetup{colorlinks=true, allcolors=blue}
\usepackage[english]{babel}
\usepackage{amsmath}
\usepackage{comment}
\usepackage{braket}
\usepackage{mathrsfs}
\usepackage{tikz}
\usepackage{mathtools}
\usepackage{amssymb}
\usetikzlibrary{arrows.meta}
\usepackage{slashed}
\usepackage{amsfonts}
\usepackage{graphicx}
\usepackage{dsfont}
\newcommand{\dd}{\mathop{}\!\mathrm{d}}
\newcommand{\tr}{\mathop{}\!\mathrm{tr}}
\title{Worldsheet instantons in type IIB theory on $\mathrm{AdS}_5\times S^5/\mathbb{Z}_L$ and twisted correlators in $\mathcal{N}=2$ circular quiver gauge theories}
\author[a]{Carlos Barredo Martínez}
\affiliation[a]{Abdus Salam Centre for Theoretical Physics,\\
Imperial College London, Prince Consort Road, SW7 2AZ, UK.}
\emailAdd{carlos.barredo21@imperial.ac.uk}
\vfill
\abstract{We investigate the string theory origin of the leading non-perturbative, strong coupling corrections to planar two-point functions of twisted half-BPS operators in four-dimensional $\mathcal{N}=2$ circular quiver gauge theories with gauge group $\mathrm{SU}(N)^L$ at equal couplings. In the dual type IIB theory on AdS$_5\times S^5/\mathbb{Z}_L$, we identify a family of unstable Euclidean saddles whose worldsheet wraps an orbifolded great two-sphere $S^2/\mathbb{Z}_L\subset S^5/\mathbb{Z}_L$ and localises at a point on AdS$_5$. We study their semiclassical contribution to the sphere partition function with two conjugate twisted vertex operator insertions. The classical action reproduces the expected exponential suppression, while the one-loop fluctuation determinants reproduce the non-trivial, twist-dependent factor $S(x)$ predicted by the field theory corrections. Our calculation also captures the distinct strong coupling scaling of the `middle' twisted sector. Using the six-dimensional effective action governing the dynamics of the twisted scalars and their AdS$_5\times S^1$ profiles, we normalise the instanton contribution relative to the perturbative correlator. We identify a geometric origin for the factor of $(-1)^k$ present in the non-perturbative corrections, where $k$ denotes the operator dimension. The remaining $k$-dependence predicted by localisation emerges from the relative normalisation of the external AdS$_5$ wavefunctions, provided the reduced vertex operator integral is $k$-independent at fixed twist. We also comment on the possible role of our saddle in contributing to analogous non-perturbative corrections to the sphere free energy at leading non-planar order.}

\begin{document}
\begin{flushright}Imperial$-$TP$-$2026$-$CBM$-$02\end{flushright}
\maketitle
\section{Introduction}
\begin{figure}[htbp]
\centering
\begin{tikzpicture}[
    node/.style={circle, draw, minimum size=0.6cm, thick},
    scale=0.9
]
\node[node] (1) at (90:2) {$1$};
\node[node] (2) at (30:2) {$2$};
\node[node] (3) at (-30:2) {$3$};
\node[node] (b1) at (-90:2) {};
\node[node] (b2) at (-150:2) {};
\node[node] (L) at (150:2) {$L$};

\draw[thick] (L) to[bend left=20] (1);
\draw[thick] (1) to[bend left=20] (2);
\draw[thick] (2) to[bend left=20] (3);
\draw[thick] (3) to[bend left=20] (b1);
\draw[thick] (b1) to[bend left=20] (b2);
\path (b2) to[bend left=20]
    coordinate[pos=0.2] (d1)
    coordinate[pos=0.5] (d2)
    coordinate[pos=0.8] (d3)
(L);
\foreach \p in {d1,d2,d3}
    \fill (\p) circle (0.05);
\end{tikzpicture}
\caption{Diagrammatic representation of the quiver theory. Nodes represent $\mathcal{N}=2$ vector multiplets in the adjoint representation of $\mathrm{SU}(N)_i$. Each line connecting adjacent nodes gives rise to an $\mathcal{N}=2$ hypermultiplet in the bifundamental representation of SU$(N)_i\times\mathrm{SU}(N)_{i+1}$. For $L=2$, an additional $\mathrm{SU}(2)_{\rm{L}}$ global symmetry arises since the two hypermultiplets connecting the two nodes may be rotated into each other.}
\label{fig:1}
\end{figure}
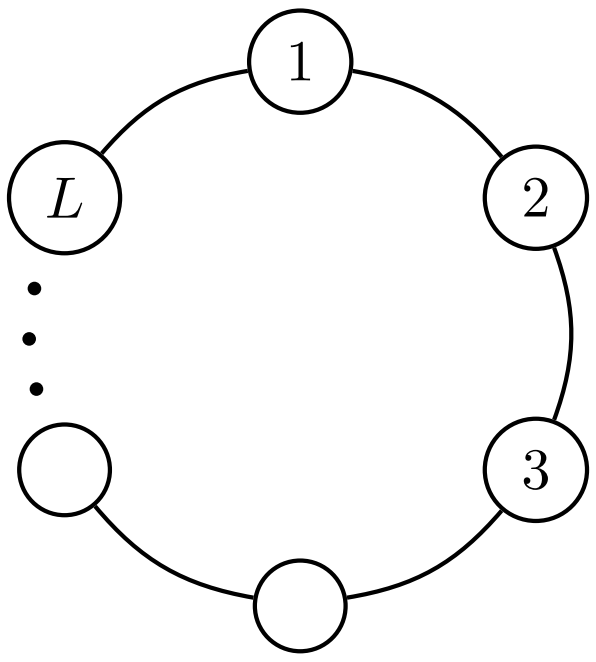

The most celebrated example of the AdS/CFT correspondence relates type IIB string theory on AdS$_5\times S^5$ background to four-dimensional $\mathcal{N}=4$ SU$(N)$ super-Yang-Mills (SYM) theory \cite{Maldacena:1997re, Witten:1998qj, Gubser:1998bc}. Arguably, the simplest generalisation of the above statement is based on taking a $\mathbb{Z}_L$ orbifold, which breaks supersymmetry by half and consequently relates type IIB string theory on an AdS$_5\times S^5/\mathbb{Z}_L$ orbifold background to a certain 4d $\mathcal{N}=2$ circular quiver gauge theory with $L$ SU$(N)$ nodes \cite{Kachru:1998ys, Oz:1998hr} (see also \cite{Lawrence:1998ja, Bershadsky:1998mb, Bershadsky:1998cb, Klebanov:1998hh, Klebanov:1999rd}). The matter content of this quiver theory may be conveniently summarised by the diagram in Figure \ref{fig:1}. 

Observables in this quiver gauge theory may be split into two categories, depending on whether they differ from their $\mathcal{N}=4$ counterparts already at planar order or not. Examples of the latter class of observables, which we term `untwisted', include the sphere free energy and the expectation value of the half-BPS circular Wilson loop defined at any one node \cite{Beccaria:2023kbl,Beccaria:2023qnu}. To probe non-trivial effects due to the orbifold at planar order, one may instead consider a class of `twisted' observables, which include two- and three-point functions of a combination of half-BPS (un)twisted operators \cite{Billo:2021rdb, Billo:2022fnb, Billo:2022gmq, Korchemsky:2025eyc, lePlat:2026ndd, lePlat:2026bvt, Ferrando:2025qkr}.

Precision tests of this correspondence involve first the computation of observables on the gauge theory side in the large $N$ regime and at arbitrary 't Hooft coupling $\lambda:=g_{\rm{YM}}^2N$.\footnote{A priori, there is an independent gauge coupling $g_{\mathrm{YM},i}$ per node. We focus on the `orbifold' point, where all the couplings are equal, namely $g_{\mathrm{YM},i}=g_{\rm{YM}}$. In this case the theory inherits integrability from its $\mathcal{N}=4$ `parent' \cite{Beisert:2005he}.} In a strong coupling expansion, these observables may then be compared with a large-tension expansion of their string theory counterparts. On the gauge theory side, recent advances in supersymmetric localisation \cite{Pestun:2007rz} have allowed for the computation of a great variety of results concerning both `twisted' and `untwisted' observables (see, for example, \cite{Korchemsky:2025eyc, Beccaria:2023qnu, Billo:2022fnb, Beccaria:2021ism, Beccaria:2022ypy, Beccaria:2023kbl, Billo:2022lrv, Pini:2017ouj, Billo:2021rdb, Beccaria:2021hvt, Russo:2012ay} and references therein). In particular, the fact that some of these observables admit a representation in terms of Fredholm determinants has led to a detailed understanding of their strong coupling expansions, including the structure of corrections exponentially suppressed by $\sqrt{\lambda}$ \cite{Beccaria:2022ypy, Korchemsky:2025eyc}.\footnote{The perturbative strong coupling expansions of these observables are divergent asymptotic series whose Borel resummation is ambiguous up to exponentially small imaginary terms. These are precisely cancelled by the inclusion of non-perturbative contributions scaling as $e^{-\#\sqrt{\lambda}}$, which ensure that the full observables are real and unambiguous \cite{Beccaria:2022ypy, Beccaria:2023qnu}.} We provide a detailed summary of the relevant localisation results in Section \ref{sect:localisation}.

On the string side, the orbifold acts by identifying points on the internal $S^5$ under the $\mathbb{Z}_L$ action
\begin{equation}\label{eq:ZLaction}
\Gamma_L\,:\,(z_1,z_2,z_3)\to (e^{i\frac{2\pi}{L}}z_1,e^{-i\frac{2\pi }{L}}z_2,z_3)\,,
\end{equation}
where $z_{1,2,3}$ denote complex embedding coordinates of the unit $S^5\subset\mathbb{C}^3$, while leaving the AdS$_5$ factor of the background untouched. The fixed locus of the orbifold action is thus the six-dimensional submanifold AdS$_5\times S^1$, with unit circle parametrised by $z_{1,2}=0$ and $\vert z_3\vert=1$. The orbifold action introduces non-trivial structure into the theory in the form of $(L-1)$ twisted sectors \cite{Dixon:1985jw, Dixon:1986jc}, generated by strings which close up to an action of $\Gamma_L^n$, where $n\in\{1,\dots, L-1\}$. There is also an untwisted sector, obtained by projecting the spectrum of the parent theory on $\mathrm{AdS}_5\times S^5$ onto states invariant under the $\mathbb{Z}_L$ action \eqref{eq:ZLaction}. Light twisted sector string states localise on AdS$_5\times S^1$, and admit a description in terms of a six-dimensional effective action \cite{Gukov:1998kk}. This description was successfully used to reproduce the leading strong coupling behaviour of two- and three-point correlators involving at most two half-BPS twisted operators from a string theory perspective \cite{Billo:2022lrv, Billo:2022fnb}. In \cite{Skrzypek:2023fkr}, it was further investigated whether $(\alpha')^3$-corrections to this effective action could account for the structure of the next-to-leading term in the strong coupling expansion of the twisted two-point function, which for $L=2$ is proportional to $\zeta(3)$. At arbitrary $L$, this next-to-leading term was shown to instead be proportional to a twist-dependent combination of polygamma functions \cite{Korchemsky:2025eyc} (see \eqref{eq:pert2pt}). Subsequently, \cite{Martinez:2025jjq} recovered exactly this non-trivial combination from the low-energy expansion of a four-point string amplitude on the flat-space orbifold $\mathbb{R}^{1,5}\times\mathbb{C}^2/\mathbb{Z}_L$, tracing its origin to the exchange of virtual twisted string states.

In this paper, we go beyond the perturbative matching described above by investigating the exponentially small corrections to the planar twisted two-point function at strong coupling. From a string theory perspective, these corrections admit a natural interpretation in terms of worldsheet instantons \cite{Drukker:2000ep, Drukker:2000rr, Gautason:2023igo}. For a given worldsheet topology and at large (effective) string tension $T$, the Euclidean string path integral may be evaluated semiclassically as a sum over classical saddle points. Separating the contribution of point-like string configurations from those of finite-area worldsheets, one may write schematically
\begin{equation}\label{eq:semiclassical}
\mathcal{Z}_{\text{string}}\simeq \mathcal{Z}_{\rm{pert}}+\sum_{\text{saddles}}e^{-S_{\rm{cl}}}Z_{\text{1-loop}}\left[1+\mathcal{O}(T^{-1})\right]\,.
\end{equation}
In the above, $S_{\rm cl}$ denotes the classical action evaluated on a given saddle, including both the product of its dimensionless area with $T$, as well as the contribution from the integral of the Kalb-Ramond two-form. Both contributions to $S_{\rm{cl}}$ vanish for point-like string configurations, and the expansion around these saddles generates a perturbative series in inverse powers of the (effective) string tension, which is collected in $\mathcal{Z}_{\rm pert}$. For worldsheet instantons of non-zero, finite area, the real part of the classical action scales linearly with $T$, giving rise to exponentially suppressed contributions at large string tension. The factor $Z_{\text{1-loop}}$ encodes the leading contribution from fluctuations around each instanton, with any vertex operator insertions understood.

This approach has recently proven particularly successful in reproducing non-perturbative corrections to the sphere free energy in ABJM theory and deformations thereof, both through semiclassical type IIA string computations and, in the M-theory regime, through the analogous quantisation of Euclidean M2-branes (see e.g. \cite{Gautason:2023igo, Beccaria:2023ujc, Giombi:2023vzu, Beccaria:2026zjj, Wang:2026ziv} and references therein). Similarly, in four-dimensional $\mathcal N=4$ SYM, the semiclassical string partition function on the disk has been successfully matched to the strong coupling expansion of the half-BPS circular Wilson loop \cite{Medina-Rincon:2018wjs, Giombi:2020mhz}. For the quarter-BPS latitude Wilson loop, an additional unstable worldsheet saddle was shown to account for an exponentially suppressed, purely imaginary contribution to the strong coupling expansion \cite{Drukker:2006ga}. A corresponding semiclassical string description of the non-perturbative, strong coupling corrections to observables in four-dimensional $\mathcal{N}=2$ orbifold theories, however, is lacking. 

\subsection{Non-perturbative corrections from localisation}\label{sect:localisation}
Let us first summarise the relevant localisation results concerning the $\frac12$-BPS twisted sector operators $T_{n,k}(x)$ of the quiver theory in Figure \ref{fig:1}. These operators live in the Coulomb branch of the theory and take the form \cite{Billo:2021rdb}
\begin{equation}\label{eq:operators}
T_{n,k}(x)=\frac{1}{\sqrt{L}}\sum_{j=1}^{L}e^{-i\frac{2\pi n}{L}j}\tr[\phi_j(x)]^k\,,\qquad \Delta=k\geq2\,,\qquad n\in\{1,2,\dots, L-1\}\,,
\end{equation}
where $\phi(x)_j$ is the complex scalar belonging to the $\mathcal{N}=2$ vector multiplet at the $j^{th}$ node of the quiver diagram. At planar order, the normalised two-point function of two twisted operators reads \cite{Beccaria:2022ypy}
\begin{equation}\label{eq:fredholm}
\mathcal{R}_{n,k}(\lambda)=\frac{\braket{T_{n,k}(x)\overline{T}_{L-n,k}(y)}}{\braket{\mathcal{O}_k(x)\mathcal{O}^{\dagger}_k(y)}_{\mathcal{N}=4}}=\mathrm{exp}\left[\mathcal{F}_{k+1}\left(\lambda,\frac nL\right)-\mathcal{F}_{k-1}\left(\lambda,\frac nL\right)\right]=\frac{\det\left(1-\sin^2(\frac{\pi n}{L})K_{k+1}\right)}{\det\left(1-\sin^2(\frac{\pi n}{L})K_{k-1}\right)}\,,
\end{equation}
where $\overline{T}_{L-n,k}(x)\equiv T_{n,k}^{\dagger}(x)$ and $\mathcal{O}_k(x)=\tr\phi^k(x)$ denotes the $\mathcal{N}=4$ counterpart of \eqref{eq:operators}. In the above, the non-trivial part of the two-point function is controlled by $\mathcal{F}_{\ell}$, which denotes the logarithm of the Fredholm determinant of the Bessel kernel $K_{\ell}$.\footnote{The matrix $K_{\ell}$ is semi-infinite and belongs to a family of Bessel matrices whose components are given by\newline $(K_{\ell})_{ij}=(-1)^{i+j}\sqrt{2i+\ell-1}\sqrt{2j+\ell-1}
\int_0^{\infty}\frac{\dd t}{t}
J_{2i+\ell-1}(\sqrt{t})J_{2j+\ell-1}(\sqrt{t})
\chi\left(2\pi(\frac{t}{\lambda})^{1/2}\right)\,,$ where $i,j\geq 1$, $J_m(\mathrm{x})$ denote Bessel functions of the first kind of order $m$ and $\chi(\mathrm{x})=-(\sinh^2(\frac {\mathrm{x}}{2}))^{-1}$ denotes the symbol of the matrix.} At strong coupling, using the expansion properties of $\mathcal{F}_{\ell}$, one finds \cite{Korchemsky:2025eyc}
\begin{equation}\label{eq:ratio}
  \resizebox{\linewidth}{!}{$\displaystyle\frac{\mathcal{R}_{n,k}(\lambda)}{\mathcal{R}^{\mathrm{pert}}_{n,k}(\lambda)}= 1+ \frac{i4(-1)^k(k-1)S(\frac{n}{L})}{\frac{n}{L}\sqrt{\lambda'}} e^{-\frac{2n\sqrt{\lambda}}{L}}\left[1+\mathcal{O}((\lambda')^{-1/2})\right]+ \frac{i4(-1)^k(k-1)S(1-\frac{n}{L})}{(1-\frac{n}{L})\sqrt{\lambda'}}e^{-2(1-\frac{n}{L})\sqrt{\lambda}}\left[1+\mathcal{O}((\lambda')^{-1/2})\right]\,,$}
\end{equation}
up to higher exponential sectors,\footnote{These sectors are of order $\mathcal{O}(e^{-2(m+\frac nL)\sqrt{\lambda}})$ and $\mathcal{O}(e^{-2(m+1-\frac nL)\sqrt{\lambda}})$, respectively, where $m\in\mathbb{Z}_{\geq 1}$.} where $\sqrt{\lambda'}\equiv
\sqrt{\lambda}-2\pi I_1\left(\frac{n}{L}\right)
$ \cite{Beccaria:2022ypy}, with
\begin{equation}
I_n(x)\equiv \frac{(-1)^n}{(2\pi)^{2n-1}(2n-2)!}\left[\psi^{(2n-2)}(x)+\psi^{(2n-2)}(1-x)-2\psi^{(2n-2)}(1)\right]\,,
\end{equation}
and
\begin{equation}\label{eq:stokes}
S(x)\equiv\frac{\Gamma(1-2x)\Gamma(1+x)^2}{\Gamma(1+2x)\Gamma(1-x)^2}\,.
\end{equation}
In \eqref{eq:ratio}, we have divided by the perturbative part of the correlator $\mathcal{R}_{n,k}^{\rm{pert}}(\lambda)$, which at strong coupling takes the form \cite{Billo:2021rdb, Korchemsky:2025eyc}
\begin{equation}\label{eq:pert2pt}
\mathcal{R}_{n,k}^{\mathrm{pert}}(\lambda)=\frac{4\pi^2}{\lambda}\frac{k(k-1)}{\sin^2(\frac{\pi n}{L})}\left(\frac{\lambda'}{\lambda}\right)^{k-1}\left[1-\frac{\pi^3}{3}\frac{(2k-1)(2k-2)(2k-3)}{(\lambda')^{3/2}}I_2\left(\frac{n}{L}\right)+\mathcal{O}((\lambda')^{-5/2})\right]\,.
\end{equation}
The ratio in \eqref{eq:ratio} thus retains the two leading sets of non-perturbative exponentially suppressed corrections of the twisted correlator at strong coupling. Let us now define 
\begin{equation}\label{eq:x}
    x=\min\left(\frac{n}{L},1-\frac{n}{L}\right)\in\left(0,\tfrac{1}{2}\right]\,,\qquad n\in\{1,2,\dots L-1\}\,.
\end{equation}
For fixed $0<x<\frac12$, the dominant non-perturbative correction is then\footnote{Strictly speaking, the denominator in the first factor of $\delta R_{n,k}^{\rm{np}}(\lambda)$ in \eqref{eq:localisationresult} as dictated by the localisation results of \cite{Korchemsky:2025eyc}, should be $\sqrt{\lambda}+\psi(x)+\psi(1-x)+2\gamma_{E}$. However, expanding this factor at strong coupling produces subleading corrections of the form $\frac{\psi(x)+\psi(1-x)+2\gamma_{E}}{\sqrt{\lambda}}$, which may be included in the $\mathcal{O}(\lambda^{-1/2})$ term inside the brackets and thus dropped from the leading-order result which we are trying to match.}
\begin{equation}\label{eq:localisationresult}
\frac{\mathcal{R}_{n,k}(\lambda)}{\mathcal{R}^{\rm{pert}}_{n,k}(\lambda)}\simeq 1+\delta\mathcal{R}_{n,k}^{\rm{np}}(\lambda)\,,\quad \delta\mathcal{R}_{n,k}^{\rm{np}}(\lambda)=\frac{i4(-1)^k(k-1)}{\sqrt{\lambda}}\frac{2^{-4x}\Gamma(x)\Gamma(\frac12-x)}{\Gamma(1-x)\Gamma(\frac{1}{2}+x)}e^{-2x\sqrt{\lambda}}\left[1+\mathcal{O}(\lambda^{-1/2})\right]\,.
\end{equation}
For the case of $x=\frac{1}{2}$, both exponential terms in \eqref{eq:ratio} contribute equally. Expanding around $x=\frac12$, one finds that the simple poles of $S(x)$ and $S(1-x)$ have opposite residues. Their singular parts thus combine to give
\begin{equation}
\lim_{x\to\frac12}
\frac{e^{-2x\sqrt{\lambda}}
-e^{-2(1-x)\sqrt{\lambda}}}{2(1-2x)}
=\sqrt{\lambda}\,e^{-\sqrt{\lambda}}\,,
\end{equation} 
so that the cancellation of the poles is accompanied by an enhancement by a factor of $\sqrt{\lambda}$ relative to \eqref{eq:localisationresult}. One thus recovers the $L=2$ result of \cite{Beccaria:2022ypy},
\begin{equation}\label{eq:L2localisationresult}
\delta\mathcal{R}_{\frac L2,k}^{\rm{np}}(\lambda)=i4(-1)^k(k-1)e^{-\sqrt{\lambda}}\left[1+\mathcal{O}(\lambda^{-1/2})\right]\,.
\end{equation}

The structure of the non-perturbative corrections above is in fact common to other observables of the quiver theory. Let us first recall the form of the free energy, which we denote by $F_L$. At fixed $L$, in the strong coupling limit, it reads \cite{Beccaria:2022ypy, Beccaria:2023qnu, Korchemsky:2025eyc}
\begin{equation}\label{eq:freenergy}
F_{L}=LF_{\mathcal{N}=4}+F_L^{(0)}+\frac{1}{N^2}F_L^{(1)}+\dots\,,\qquad F_{\mathcal{N}=4}=-\frac{1}{2}(N^2-1)\log\lambda\,,
\end{equation}
where the dots denote subleading corrections at large $N$. Unlike in the case of the two-point function, planar equivalence to $\mathcal{N}=4$ SYM implies the absence of non-perturbative corrections at leading order in large $N$ for $F_L$. Such corrections arise at first non-planar order, and are encoded as $\delta_{\rm{np}}F_L^{(0)}$ in the term
\begin{equation}\label{eq:F0}
F_L^{(0)}=F^{(0)}_{\rm{pert}}+\delta_{\rm{np}} F_L^{(0)}\,,\qquad F_{\text{pert}}^{(0)}=\frac{(L^2-1)}{6L}\sqrt{\lambda}-\frac{(L-1)}{2}\log\lambda+\dots\,,
\end{equation}
where the dots now denote subleading terms at large $\lambda$.\footnote{Understanding the structure of the perturbative part $F_{\text{pert}}^{(0)}$ of the free energy from the string side remains an open problem (see remarks in \cite{Beccaria:2021ism, Beccaria:2022ypy, Beccaria:2023kbl}) to which we hope to return in the future.} The non-perturbative correction receives contributions from each twisted sector with different degrees of exponential suppression. In particular, using the formulae in \cite{Beccaria:2023qnu, Korchemsky:2025eyc}, we find that the contribution to $\delta_{\rm{np}}F_L^{(0)}$ from an arbitrary twisted sector $n$, with $x$ defined in \eqref{eq:x}, is
\begin{equation}\label{eq:npfreenergy}
\delta_{\rm{np}}^{(x)}F_L^{(0)}= \begin{dcases}
-\frac{i}{2\sqrt{\lambda}}\,\frac{2^{-4x}\,\Gamma(x)\,\Gamma\!\left(\tfrac 12-x\right)}{\Gamma(1-x)\,\Gamma\!\left(\tfrac 12+x\right)}\,e^{-2x\sqrt{\lambda}}\left[1+\mathcal{O}(\lambda^{-1/2})\right], & \qquad x\neq\frac 12\,,\\[2ex]
-\frac{i}{2}\,e^{-\sqrt{\lambda}}\left[1+\mathcal{O}(\lambda^{-1/2})\right], & \qquad x=\frac 12\,.
\end{dcases}
\end{equation}
As in \eqref{eq:localisationresult} and \eqref{eq:L2localisationresult}, the prefactor of the leading non-perturbative correction is of order $\lambda^{-1/2}$ at generic twist and of order one at half-twist.\footnote{For $L=2$, the expression in \eqref{eq:npfreenergy} fixes the previously undetermined coefficient $c_1$ in eq.~(4.34) of \cite{Beccaria:2022ypy} to $c_1=-\frac12$.}

For even $L$, we find that the ratios of the leading non-perturbative corrections to the twisted two-point function and $F_L^{(0)}$ at arbitrary twist to the respective corrections at half-twist are equal. For fixed $0<x<\frac 12$, one finds
\begin{equation}\label{eq:invariantratios}
  \frac{\delta\mathcal{R}_{n,k}^{\rm{np}}}{\delta\mathcal{R}_{\frac L2,k}^{\rm{np}}}\simeq \frac{\delta_{\rm{np}}^{(x)}F_L^{(0)}}{\delta_{\rm{np}}^{(\frac 12)}F_L^{(0)}}=\frac{2^{-4x}\,\Gamma(x)\Gamma(\frac12-x)}{\Gamma(1-x)\Gamma(\frac 12+x)}\frac{e^{-(2x-1)\sqrt{\lambda}}}{\sqrt{\lambda}}\,,
\end{equation}
to leading order in strong coupling. Notice, however, that these non-perturbative corrections arise at different orders in the large $N$ expansion. The correlator \eqref{eq:fredholm} is normalised with respect to its $\mathcal{N}=4$ counterpart, namely, it is effectively normalised by a factor of $1/N^2$, whereas the coefficient $F_L^{(0)}$ of the free energy is of order $N^0$.

We next consider the half-BPS circular Wilson loop defined in \cite{Beccaria:2023qnu}. Similarly to the free energy, planar equivalence with $\mathcal{N}=4$ SYM precludes the presence of twist-dependent non-perturbative corrections at leading order in large $N$ for this observable. Its expectation value reads \cite{Rey:2010ry, Beccaria:2023qnu}
\begin{equation}\label{eq:nodecircularWL}
W_L^{(j)}=\frac{1}{N}\left\langle\tr\mathcal{P}\exp\left(g_{\rm{YM}}\oint\dd s\left[i A_j^{\mu}(x)\dot{x}_\mu(s)+\frac{1}{\sqrt{2}}\left(\phi_j(x)+\phi_j^*(x)\right)\right]\right)\right\rangle\,,
\end{equation}
where the fields at each node are integrated along a circle of unit radius. One of the key results of \cite{Beccaria:2021ksw, Beccaria:2023qnu} is that
\begin{equation}\label{eq:WLvev}
    \mathcal{W}_L^{(j)}\equiv \frac{W_L^{(j)}}{W_{\mathcal{N}=4}}=1-\frac{\lambda^2}{4LN^2}\partial_{\lambda}F_L^{(0)}+\mathcal{O}(N^{-4})\,,\qquad W_{\mathcal{N}=4}\equiv \frac{2}{\sqrt{\lambda}}\mathrm{I}_1(\sqrt{\lambda})+\mathcal{O}(1/N^2)\,,
\end{equation}
holds for arbitrary values of the `t Hooft coupling $\lambda$ and orbifold group order $L$.\footnote{The apparent $\mathcal{O}(1/N^2)$ difference of the first non-planar Wilson loop coefficients with respect to $F_L^{(0)}$ can be traced back to their normalisation with respect to their $\mathcal{N}=4$ counterpart. The first non-planar corrections to the free energy and circular Wilson loop are suppressed by $1/N^2$ with respect to their planar parts and are thus of the same order in the large $N$ expansion.} Given the above relation, the leading, non-perturbative, strong coupling correction to the ratio of Wilson loop expectation values from an arbitrary twisted sector labeled by $x$ reads
\begin{equation}\label{eq:WLnpcorrection}
    \delta_{\rm np}^{(x)}\mathcal{W}_L^{(j)} =\begin{dcases}\displaystyle-\frac{i \lambda}{8LN^2}\,\frac{x2^{-4x}\Gamma(x)\Gamma(\frac12-x)}{\Gamma(1-x)\Gamma(\frac12+x)}
    e^{-2x\sqrt{\lambda}}
    \left[1+\mathcal O(\lambda^{-1/2})\right]\,,
    & x\neq\frac12\,,
    \\[3mm]
    \displaystyle
    -\frac{i\lambda^{3/2}}{16LN^2}\,
    e^{-\sqrt{\lambda}}
    \left[1+\mathcal O(\lambda^{-1/2})\right]\,,
    & x=\frac12\,.
    \end{dcases}
\end{equation}
Combining the above result with the relation in \eqref{eq:WLvev}, one finds that the ratio $\delta_{\rm{np}}^{(x)}\mathcal{W}_L^{(j)}/\delta_{\rm{np}}^{(\frac 12)}\mathcal{W}_L^{(j)}$ is equal to $2x$ times \eqref{eq:invariantratios}.
\subsection{Summary of results}
The main results of this paper concern the reproduction of the non-perturbative, strong coupling corrections \eqref{eq:localisationresult} and \eqref{eq:L2localisationresult} arising at planar order for the two-point function of twisted sector operators in the circular quiver theory from string theory. 

To this end, in Section \ref{sect:21} we first construct a family of classical saddles for which the Euclidean worldsheet localises at a point on AdS$_5$ but wraps the orbifolded great two-sphere $S^2/\mathbb{Z}_L\subset S^5/\mathbb{Z}_L$. The conical tips of the orbifolded great two-sphere sit at antipodal points on the fixed $S^1$ by the action \eqref{eq:ZLaction}. The monodromies imposed by the twisted vertex operators constrain the allowed wrapping numbers, with the minimal wrapping in each twisted sector reproducing the leading exponential suppression by $2x\sqrt{\lambda}$ predicted by localisation. In this semiclassical regime, the central object to be computed is therefore \eqref{eq:semiclassical} with two `conjugate' twisted vertex operator insertions (with twist labels $n$ and $L-n$ respectively, cf. \eqref{eq:fredholm}). We therefore provide some general remarks concerning twisted vertex operator insertions into the (genus zero) string theory path integral in Section \ref{sect:22}. 

Section \ref{sect:oneloop} computes the spectrum of quadratic fluctuations around these saddles. Technical details on the derivation of the bosonic and fermionic fluctuation spectra are presented in Appendices \ref{sect:bosonicfluct} and \ref{sect:fermionicspectrum}, respectively, while a derivation of the collective coordinate measures is given in Appendix \ref{sect:collective}. The corresponding one-loop determinant reproduces the twist-dependent factor \eqref{eq:stokes} governing the non-perturbative corrections to the two-point function. At half-twist, localisation predicts an enhancement by a factor of $\sqrt{\lambda}$ relative to the generic twist result. From a worldsheet perspective, this may be understood directly from the fluctuation spectrum of the classical solution, which features two additional bosonic zero modes at half-twist whose collective coordinate measure precisely accounts for the additional factor of $\sqrt{\lambda}$. 

In Section \ref{sect:24}, we identify the string theory origin of the $k$-dependent factors in \eqref{eq:localisationresult} by using the six-dimensional effective action to normalise the external twisted scalars. Since the two tips of $S^2/\mathbb{Z}_L$ lie at antipodal points of the fixed $S^1$, the product of the conjugate Kaluza–Klein (KK) harmonics naturally carries the phase $(-1)^k$. For $k>2$, we show that the product of the two AdS$_5$ bulk-to-boundary normalisations, divided by the corresponding coefficient in the perturbative twisted two-point function, is proportional to $(k-1)$. What remains is a vertex integral over the AdS$_5$ position and the eight fermionic collective coordinates. The requirement of matching to the field theory prediction implies that, at fixed twist, this reduced integral should be independent of $k$.

Interestingly, the same Fredholm determinants govern the first non-planar corrections to the sphere free energy and the half-BPS circular Wilson loop \cite{Beccaria:2023qnu}. In Section \ref{sect:3}, comparing the leading non-perturbative corrections in \eqref{eq:npfreenergy} and \eqref{eq:WLnpcorrection} to those of the planar twisted correlator \eqref{eq:localisationresult}, we comment on how the same worldsheet instanton might contribute to the free energy at next-to-leading order in the genus expansion.

\section{String theory interpretation of non-perturbative corrections}\label{sect:2}
\subsection{Worldsheet instantons wrapping $S^2/\mathbb{Z}_L\subset S^5/\mathbb{Z}_L$}\label{sect:21}
The exponential suppression of the localisation results \eqref{eq:localisationresult} and \eqref{eq:L2localisationresult} suggest that the appropriate saddle should be a Euclidean fundamental string with classical action equal to $2x\sqrt{\lambda}$ in units of the AdS radius. We thus begin by constructing a family of classical string solutions for which the Euclidean worldsheet is localised at a point in AdS$_5$ and wraps $S^2/\mathbb{Z}_L\subset S^5/\mathbb{Z}_L$.\footnote{A priori, the natural candidate would be a string wrapping one of the resolution two-cycles of the orbifold geometry. In the $L=2$ case, the transverse $\mathbb{C}^2/\mathbb{Z}_2$ singularity admits an Eguchi-Hanson resolution \cite{Eguchi:1978xp,Eguchi:1978gw, Douglas:1996sw}, whose resolution two-sphere has area $\pi a^2$, with $a>0$ the resolution parameter. A singly wound classical fundamental string solution has action equal to $S_{\rm{cl}}=\frac{a^2\sqrt{\lambda}}{2}+i\pi\,,$
where $\frac{1}{4\pi^2\alpha'}\int B_2=\frac{1}{2}$ is the period of the $B_2$ field wrapping the resolution cycle at the orbifold point \cite{Aspinwall:1994ev}, yielding the imaginary contribution to $S_{\rm{cl}}$. As $a\to 0$, the resolution cycle collapses and one recovers the singular $\mathbb{C}^2/\mathbb{Z}_2$ transverse background. The `area' part of the real action thus vanishes. As noted in \cite{Zarembo:2020tpf}, there is thus no obvious way to match the $e^{-\sqrt{\lambda}}$ factor from localisation in this limit.} The instability of these solutions will be established in Section \ref{sect:oneloop} by identifying a negative mode in the bosonic fluctuation spectrum.

\begin{figure}[htbp]
  \centering
  \resizebox{0.75\linewidth}{!}{%
  \begin{tikzpicture}[
    line cap=round, line join=round, font=\normalsize,
    edge/.style={draw=black!90, line width=.76pt},
    back/.style={draw=black!65, line width=.58pt,
                 dash pattern=on 2.8pt off 2.2pt},
    profile/.style={draw=blue!46!black, line width=.74pt,
                    dash pattern=on 3.6pt off 2.6pt},
    pics/markpoint/.style={code={
       \draw[black, line width=1pt] (-.055,-.055) -- (.055,.055)
                                     (-.055,.055) -- (.055,-.055);
    }}
  ]
  % AdS projection. The entire worldsheet maps to X_0.
  \begin{scope}
    \coordinate (X) at (0,1.38);
    \coordinate (y1) at (-1.64,-1.24);
    \coordinate (y2) at ( 1.64,-.84);
    \draw[edge,fill=blue!6]
      (-3.52,-.68) -- (2.06,.00) -- (3.52,-1.40)
                    -- (-2.06,-2.08) -- cycle;
    \draw[profile] (y1) -- (X)
       node[pos=.54,left=3pt] {$\Phi_{n,k}$};
    \draw[profile] (y2) -- (X)
       node[pos=.52,right=3pt] {$\Phi_{n,k}^{*}$};
    \fill (X) circle[radius=1.95pt];
    \node[above=3pt] at (X) {$x_0^A$};
    \foreach \p in {y1,y2} \pic at (\p) {markpoint};
    \node[below=1pt] at (y1) {$\vec y_1$};
    \node[below=1pt] at (y2) {$\vec y_2$};
    \node at (0,-1.26) {$\partial\mathrm{AdS}_5$};
    \node at (0,-2.70) {(a)\quad$\mathrm{AdS}_5$};
  \end{scope}

  % Internal projection. The fixed circle is shown in perspective.
  \begin{scope}[xshift=7.30cm]
    \def\orbRadius{2.32}
    \def\spindleA{1.02}
    \def\spindleB{.415}
    \draw[edge] (0,0) circle[radius=\orbRadius];
    \begin{scope}[rotate=14]
      \coordinate (P1) at (-\spindleA,0);
      \coordinate (P2) at ( \spindleA,0);
      \draw[back] (0,\orbRadius) arc[start angle=90,end angle=270,
               x radius=\spindleA,y radius=\orbRadius];
      \draw[edge] (0,\orbRadius) arc[start angle=90,end angle=-90,
               x radius=\spindleA,y radius=\orbRadius];
      \draw[edge,fill=red!13] (P1)
        .. controls ({-\spindleA/3},{4*\spindleB/3}) and ({\spindleA/3},{4*\spindleB/3}) .. (P2)
        .. controls ({\spindleA/3},{-4*\spindleB/3}) and ({-\spindleA/3},{-4*\spindleB/3}) .. cycle;
      \foreach \u in {-.60,0,.60}{
        \pgfmathsetmacro{\ribHeight}{\spindleB*(1-(\u/\spindleA)^2)}
        \pgfmathsetmacro{\ribWidth}{.40*\ribHeight}
        \pgfmathsetmacro{\ribShift}{-2*\spindleB*\u*\ribWidth/(\spindleA^2)}
        \draw[draw=black!83,line width=.58pt] (\u,\ribHeight)
          .. controls ({\u+\ribWidth},{\ribHeight+\ribShift}) and ({\u+\ribWidth},{-\ribHeight-\ribShift}) .. (\u,-\ribHeight);
        \draw[draw=black!60,line width=.48pt,dash pattern=on 1.65pt off 1.3pt]
          (\u,-\ribHeight) .. controls ({\u-\ribWidth},{-\ribHeight+\ribShift}) and ({\u-\ribWidth},{\ribHeight-\ribShift}) .. (\u,\ribHeight);
      }
    \end{scope}
    \foreach \p in {P1,P2} \pic at (\p) {markpoint};
    \node[left=1pt] at (P1) {$\psi_0$};
    \node[right=1pt] at (P2) {$\psi_0\,{+}\,\pi$};
    \node at (-.19,.90) {$S^2/\mathbb Z_L$};
    \node[right,inner sep=2pt] at (0.85,1.29) {$S^1$};
    \node at (0,-2.70) {(b)\quad$S^5/\mathbb Z_L$};
  \end{scope}
  \end{tikzpicture}%
  }
  \caption{Projections of the classical solution \eqref{eq:saddle}. Here, $\Phi_{n,k}$ and $\Phi_{n,k}^{*}$ denote the six-dimensional profiles of the conjugate twisted scalars on AdS$_5\times S^1$ (see \eqref{eq:twistedscalarprofile}). (a) Their AdS$_5$ factors (dashed lines) are sourced at boundary points $\vec{y}_{1,2}$ respectively, and are evaluated at the bulk point $x_0^A$, where the worldsheet localises. (b) The worldsheet wraps the orbifolded two-sphere $S^2/\mathbb Z_L\subset S^5/\mathbb{Z}_L$, shaded in red. The two punctures at $\zeta=0,\infty$ map to its antipodal tips at $\psi_0$ and $\psi_0+\pi$, respectively, on the fixed $S^1$, where the corresponding circle harmonics are evaluated.}
  \label{fig:2}
\end{figure}
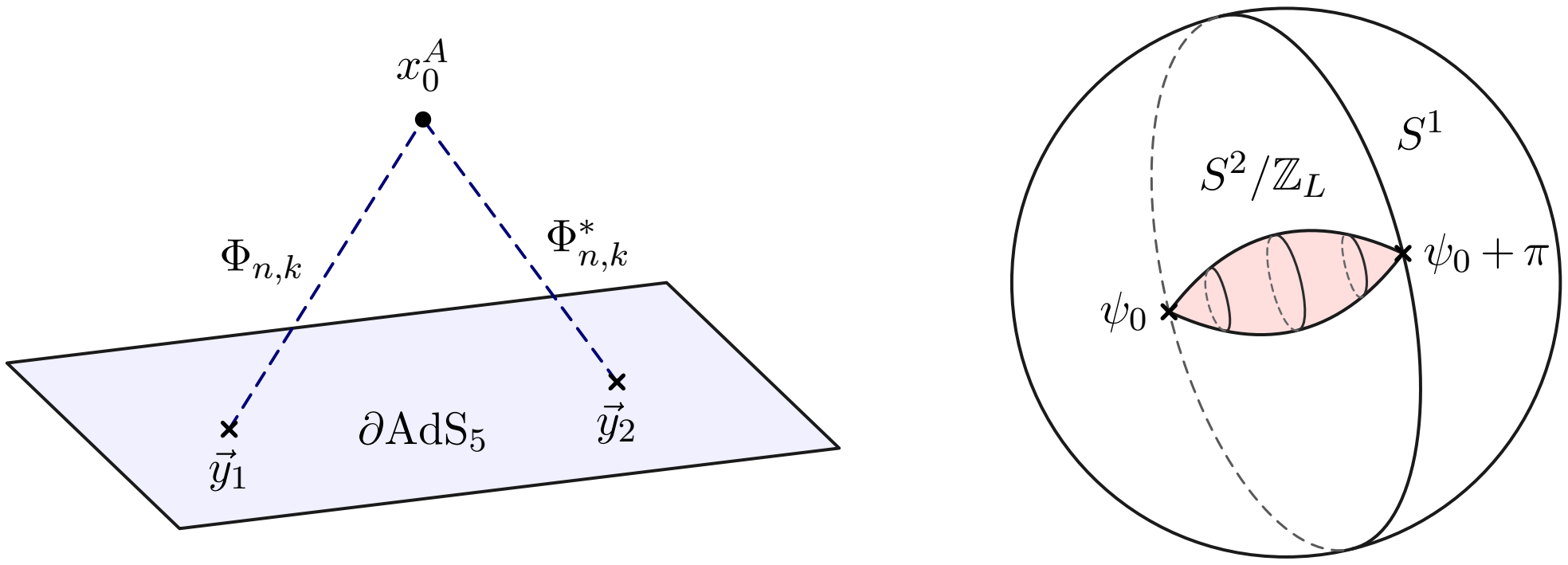

Geometrically, the orbifolded great two-sphere $S^2/\mathbb{Z}_L$ may be obtained by taking the $\mathbb{Z}_L$ quotient of the intersection of $S^5$ with the real three-plane $P$, namely
\begin{equation}
(P\cap S^5)/\mathbb{Z}_L\simeq S^2/\mathbb{Z}_L\,,\qquad P\equiv\{ z_2=0\,, \mathrm{Im}(z_3)=0\}\simeq\mathbb{R}^3\,.
\end{equation}
Allowing also for a rotation through $\psi_0$ along the fixed $S^1$, we parametrise $S^2/\mathbb{Z}_L$ as
\begin{equation}
    z_1=\sin\theta\, e^{i\phi}\,,\qquad z_2=0\,,\qquad z_3=e^{i\psi_0}\cos\theta\,,\qquad 0\leq\theta\leq\pi\,,\qquad\phi\sim\phi+\frac{2\pi}{L}\,.
\end{equation}
Its two poles lie at antipodal points $\psi_0$ and $\psi_0+\pi$ on the fixed $S^1\subset S^5/\mathbb{Z}_L$ (see Figure \ref{fig:2} for a depiction of the geometry). Its induced metric and (dimensionless) area are given by
\begin{equation}\label{eq:spindlemetric}
    \dd s^2_{S^2/\mathbb{Z}_L}=\dd\theta^2+\sin^2\theta\,\dd\phi^2\,,\qquad A(S^2/\mathbb{Z}_L)=\frac{4\pi}{L}\,,
\end{equation}
with deficit angle equal to $\frac{2\pi}{L}(L-1)$ at each pole.

Working in conformal gauge, we parametrise the worldsheet by Euclidean coordinates
\begin{equation}
\zeta=e^{\tau+i\sigma}\,,\qquad -\infty<\tau<\infty\,,\qquad \sigma\sim\sigma+2\pi\,,
\end{equation}
where $\zeta\,:\mathbb{R}\times S^1\to S^2\backslash\{0,\infty\}$ maps the Euclidean cylinder onto a twice-punctured two-sphere. At fixed $\tau$, the closed string winds around a circle of latitude on the target $S^2/\mathbb{Z}_L$. As $\tau$ runs over its range, the string sweeps out the surface from one pole to the other. In terms of coordinates on the covering space AdS$_5\times S^5$, the ansatz is
\begin{equation}\label{eq:saddle}
    x_{\rm{AdS}_5}^{A}=x_0^{A}\,,\qquad  z_1(\tau,\sigma)=\sin\theta(\tau) e^{i(\mu\sigma+\phi_0)}\,,\qquad z_2(\tau,\sigma)=0\,,\qquad z_3(\tau,\sigma)=e^{i\psi_0}\cos\theta(\tau)\,,
\end{equation}
where $\phi_0,\psi_0\in\mathbb{R}$, and we have defined
\begin{equation}
 \mu=\tilde{m}+\frac nL\,,\qquad\tilde{m}\in\mathbb{Z}\,,
\end{equation}
as the winding parameter, whose fractional part is fixed by the twisted boundary conditions \cite{Ideguchi:2004wm, BarredoMartinez:2026wzn}. In the $n^{th}$ twisted sector, these read 
\begin{equation}\label{eq:orbifoldBCs}
z_1(\tau,\sigma+2\pi)=e^{i\frac{2\pi n}{L}}z_1(\tau,\sigma)\,,\qquad  z_2(\tau,\sigma+2\pi)=e^{-i\frac{2\pi n}{L}}z_2(\tau,\sigma)\,,\qquad  z_3(\tau,\sigma+2\pi)=z_3(\tau,\sigma)\,.
\end{equation}
The equation of motion and Virasoro constraint reduce to
\begin{equation}
    \ddot\theta(\tau)-\mu^2\sin\theta(\tau)\cos\theta(\tau)=0\,,\qquad \dot\theta(\tau)^2-\mu^2\sin^2\theta(\tau)=0\,,
\end{equation}
where a dot denotes a derivative with respect to $\tau$. The above are solved by
\begin{equation}\label{eq:thetasoln}
\theta(\tau)=2\arctan\left(e^{\vert \mu\vert(\tau-\tau_0)}\right)\,,\qquad \tau_0\in\mathbb{R}\,.
\end{equation}
In terms of the embedding coordinates, the solution reads
\begin{equation}\label{eq:embeddedsoln}
z_1(\tau,\sigma)=\mathrm{sech}\,\big(\vert \mu\vert(\tau-\tau_0)\big)e^{i(\mu\sigma+\phi_0)}\,,\quad z_2(\tau,\sigma)=0\,,\quad z_3(\tau,\sigma)=-e^{i\psi_0}\tanh\big(\vert \mu\vert(\tau-\tau_0)\big)\,,
\end{equation}
and its induced metric is
\begin{equation}\label{eq:inducedmetric}
    \dd s^2_{\rm{ind}}=\mu^2\mathrm{sech}^2\big(\vert \mu\vert(\tau-\tau_0)\big)(\dd\tau^2+\dd\sigma^2)=\dd\theta(\tau)^2+\mu^2\sin^2\theta(\tau)\dd\sigma^2\,,
\end{equation}
describing a surface that is topologically a two-sphere with cone angle $2\pi\vert\mu\vert$ at each pole. Since $\phi$ changes by $2\pi\mu$ as $\sigma$ runs from $0$ to $2\pi$, while its period on the target $S^2/\mathbb{Z}_L$ is $\frac{2\pi}{L}$, the wrapping multiplicity is given by $\vert\mu\vert L=\vert\tilde{m}L+n\vert$. For a single wrapping, namely when $\vert\tilde{m}L+n\vert=1$, corresponding to $(\tilde{m},n)=(0,1)$ or $(\tilde{m},n)=(-1,L-1)$, the induced metric of the punctured worldsheet \eqref{eq:inducedmetric} coincides with that of the target orbifolded two-sphere \eqref{eq:spindlemetric}. For $\vert\mu\vert L>1$, the map is branched at both poles.\footnote{The solution $\theta(\tau)=2\arctan\big(e^{-\vert\mu\vert(\tau-\tau_0)}\big)$ at the level of \eqref{eq:thetasoln} is also possible. It interchanges the poles and reverses the wrapping orientation of the worldsheet around the target $S^2/\mathbb{Z}_L$ without changing the area.} 

In terms of $\zeta$, the classical solution \eqref{eq:embeddedsoln} becomes
\begin{equation}
z_1(\zeta,\bar{\zeta})=\frac{2\zeta^{\mu}}{1+\vert\zeta\vert^{2\mu}}\,,\qquad z_2(\zeta,\bar{\zeta})=0\,,\qquad z_3(\zeta,\bar{\zeta})=e^{i\psi_0}\frac{1-\vert\zeta\vert^{2\mu}}{1+\vert\zeta\vert^{2\mu}}\,,
\end{equation}
after restricting to the purely fractional winding branch with $\mu=\frac nL$. Note that translations of $\tau$ and $\sigma$ remove $\tau_0$ and $\phi_0$, which act as residual conformal transformations $\zeta\to \alpha\zeta$ preserving both punctures, where $\alpha\in S^2\backslash\{0,\infty\}$. A counter-clockwise rotation about the pole at $\zeta=0$ ($\zeta\to e^{i2\pi}\zeta$) results in $z_1\to e^{i2\pi\mu}z_1,\,\,z_3\to z_3$, for the lifted embedding. Near $\zeta=\infty$, we instead use the local coordinate $w=\zeta^{-1}$, in terms of which the embedding becomes
\begin{equation}
    z_1(w,\bar{w})=\frac{2\bar{w}^\mu}{1+\vert w\vert^{2\mu}}\,,\qquad z_2(w,\bar{w})=0\,,\qquad z_3(w,\bar{w})=e^{i\psi_0}\frac{\vert w\vert^{2\mu}-1}{1+\vert w\vert^{2\mu}}\,.
\end{equation}
Similarly, a counter-clockwise loop around $w=0$ then introduces the inverse monodromy, giving $z_1\to e^{-i2\pi\mu}z_1,\, z_3\to z_3$. Both continuations therefore satisfy
\begin{equation}\begin{split}
X(e^{i2\pi}\zeta, e^{-i2\pi}\bar{\zeta})=\Gamma_L^nX(\zeta,\bar{\zeta})\,,\quad X_{\infty}(e^{i2\pi}w,e^{-i2\pi}\bar{w})=\Gamma_L^{-n}X_{\infty}(w,\bar{w})\,,
\end{split}\end{equation}
where $X(\zeta,\bar{\zeta})\equiv \left(z_1(\zeta,\bar{\zeta}), z_2(\zeta,\bar{\zeta}),z_3(\zeta,\bar{\zeta})\right)$ and $X_{\infty}(w,\bar{w})\equiv X(w^{-1},\bar{w}^{-1})$. These conditions are precisely the bosonic monodromies imposed by two conjugate twist operator insertions at $\zeta=0$ and $\zeta=\infty$, respectively (cf. (3.10) in \cite{Martinez:2025jjq}), obeying
\begin{equation}
\Gamma_L^n\,\Gamma_L^{L-n}=1\,.
\end{equation}
The classical action of a Euclidean fundamental string reads
\begin{equation}
 S_{\rm{cl}}=\mathrm{A}+\frac{i}{2\pi\alpha'}\int_{\Sigma}X^{*}B_2\,,\qquad \mathrm{A}=T\int\dd\sigma\dd\tau
\,\sqrt{h}\,,  \qquad T\equiv \frac{\sqrt{\lambda}}{2\pi}\,,\qquad h\equiv \det h_{ab}\,,
\end{equation}
where we denote by $\mathrm{A}$ the product of the (effective) string tension $T$ and the (dimensionless) area of the worldsheet. The second term refers to the pullback of the ten-dimensional NSNS two-form onto the worldsheet, which does not contribute in this case and has been included for full generality. Evaluating the above on the solution \eqref{eq:embeddedsoln}, one finds
\begin{equation}\label{eq:classicalaction}
   \mathrm{A}=T\int_0^{2\pi}\dd\sigma\int_{-\infty}^{\infty}\dd\tau\,\mu^2\mathrm{sech}^2\big(\vert \mu\vert(\tau-\tau_0)\big)=2\left\vert\tilde{m}+\frac{n}{L}\right\vert\sqrt{\lambda}\,.
\end{equation}
At fixed twist $n$, the branches $\tilde{m}=0$ and $\tilde{m}=-1$ have opposite orientations and wrapping multiplicities $n$ and $L-n$, respectively. The first minimises the action when $n<\frac{L}{2}$ and the second when $n>\frac{L}{2}$, both being degenerate at $n=\frac{L}{2}$. The minimal classical action therefore takes the value
\begin{equation}\label{eq:Scl}
    S_{\rm{cl}}=\mathrm{A}(x)=2x\sqrt{\lambda}\,,\qquad x=\min\left(\frac{n}{L}, 1-\frac{n}{L}\right)\,,
\end{equation}
which correctly reproduces the exponential term of the localisation result in \eqref{eq:localisationresult}, as well as \eqref{eq:npfreenergy} and \eqref{eq:WLnpcorrection}. At half-twist, it correctly reduces to \eqref{eq:L2localisationresult}.

\subsection{Twisted insertions in the genus-zero string path integral}\label{sect:22}
The fractional winding in \eqref{eq:embeddedsoln} is allowed on the sphere because the two twisted vertex operators prescribe non-trivial monodromies around the marked points. We now explain how these monodromies enter the string path integral and what further information is supplied by the physical vertex operators. This section relies on the results of \cite{Sharpe_2002, Dixon:1986qv, Hamidi:1986vh}.

At genus zero, the worldsheet $\Sigma$ is fixed to be a two-sphere, and one may prescribe (twisted) vertex operator insertions $V_i$ at points $\zeta_i\in\Sigma$. The holonomy around each insertion is fixed by the twist label of the corresponding vertex operator (i.e. an insertion $V_{n_i}(\zeta_i)$, with $n_i\in\{0,1\dots, L-1\}$, implies a holonomy $\rho(s_i)=\Gamma_L^{n_i}$, where $s_i$ denotes an anti-clockwise loop encircling the insertion point $\zeta_i$) \cite{Hamidi:1986vh}.

It is important to distinguish between the specification of a twisted sector of the string Hilbert space and the choice of an external string state within that sector. The former is determined entirely by the monodromy of the worldsheet fields around the insertion point. The physical vertex operator, however, selects a particular state within that sector \cite{Dixon:1986qv}. For example, at fixed twist $n$, the vertex operators $V_{n,k}$ relevant to our computation impose identical monodromies at arbitrary $k$, but couple to twisted scalars carrying different KK momenta $k$ along the fixed $S^1$. This distinction allows us to identify candidate classical saddles and study their fluctuation spectra without requiring explicit expressions for the full physical vertex operators.

To implement these boundary conditions in the string path integral, one first sums over holonomy representations $\rho\,:\pi_1(\widetilde{\Sigma})\to\mathbb{Z}_L$ on the `punctured' worldsheet $\widetilde\Sigma\equiv \Sigma\backslash\{\zeta_i\}$ compatible with the prescribed twists. Within each holonomy representation, one must then integrate over the set of single-valued maps $(M)$ from the universal cover $\widehat{\Sigma}$ of $\tilde{\Sigma}$ into the covering target space, up to the holonomies specified by the given representation $\rho$.\footnote{For $S^2\backslash\{\zeta_1,\zeta_2\}$, the universal cover is the complex plane $\mathbb{C}$.} In particular, for the bosons, one needs to integrate over\footnote{The GS fermions should be twisted by the lift of the same holonomies $\rho$ to the spin bundle (cf. Appendix \ref{sect:fermionicspectrum}).}
\begin{equation}
\mathcal{F}_\rho=\{M:\widehat{\Sigma}\to \mathrm{AdS}_5\times S^5\vert\,M(s\cdot p)=\rho(s)\cdot M(p),\;\forall s\in \pi_1(\widetilde{\Sigma})\,,\,\forall p\in\widehat{\Sigma}\}\,.
\end{equation}

In conformal gauge, the unnormalised sphere amplitude with $N$ twisted insertions then takes the schematic form
\begin{equation}
\mathcal{A}_{N}^{(0)}\;\sim\;\frac{g_s^{-2}}{L}\int\frac{\prod_{i=1}^N\dd^2\zeta_i}{\text{vol}\,\mathrm{PSL(2,\mathbb{C})}}\,\sum_{\rho}\,\int_{\mathcal{F}_\rho}\mathcal{D}\mathcal{X}\;e^{-S_{\mathrm{GS}}[\mathcal{X}]}\prod_{i=1}^{N} V_{n_i}(\zeta_i)\,,
\end{equation}
where $\mathcal{X}$ collectively denotes (bosonic and fermionic) worldsheet fields, with the appropriate ghost contributions and $\kappa$-symmetry gauge fixing understood. The factor of $\frac 1L$ accounts for the equivalence of maps in $\mathcal{F}_\rho$ related by $\mathbb{Z}_L$ rotations and division by the volume of the Möbius group removes the residual gauge redundancy. 

For $L=1$, the punctures are still present, but the holonomy sum reduces to the single sector spanned by $\rho_0\,:\pi_1(\tilde{\Sigma})\to \mathbb{Z}_1=\{e\}$, so that the holonomies around any insertion become $\rho(s_i)=e$. Consequently, all vertex operators are untwisted (i.e. $V_{n_i}\to V_i$) and the monodromy conditions reduce to ordinary single-valuedness of the worldsheet fields. Since all vertex operators are now untwisted, they may be represented as ordinary local insertions in the worldsheet theory on $S^2$. This recovers the standard formulation of the genus zero string path integral in terms of single-valued worldsheet fields on AdS$_5\times S^5$ \cite{Green:1987sp, Buchbinder:2011jr}
\begin{equation}
    \mathcal{A}_{N}^{(0)}\bigg\vert_{L=1}\sim \frac{g_s^{-2}}{\text{vol}\,\mathrm{PSL}(2,\mathbb{C})}\int\mathcal{D}\mathcal{X}e^{-S_{\rm{GS}}[\mathcal{X}]}\prod_{i=1}^N\int_{S^2}\dd^2\zeta_i\,V_i(\zeta_i)\,.
\end{equation}

In the saddle-point approximation, the functional integral over a given set of maps $\mathcal{F}_\rho$ is then given by a sum over classical configurations (labelled by $\alpha$) compatible with the prescribed monodromies and insertion conditions \cite{Dixon:1986qv}. In the notation of \cite{Gautason:2023igo}, the saddle-point expansion reads
\begin{equation}\label{eq:oneloopZ}
    \mathcal{A}_{N}^{(0)}\simeq \frac{1}{L}\sum_{\rho}\sum_{\alpha\in\,\text{saddles}(\mathcal{F}_\rho)}e^{-S_{\rm{FT}}^{(\alpha)}-S_{\rm{cl}}^{(\alpha)}}C_{\alpha}^{(2)}(\text{Sdet}'\mathbb{K}_\alpha)^{-1/2}Z_{\text{zero-modes}}^{(\alpha)}\left[\prod_{i=1}^NV_{n_i}(\zeta_i)\right]\,,
\end{equation}
where
\begin{equation}
S_{\rm{FT}}^{(\alpha)}=\frac{1}{4\pi}\int_{\Sigma}\dd^2\sigma\sqrt{h_\alpha}\,\mathcal{R}[h_\alpha]\Phi(X_\alpha)\,,
\end{equation}
denotes the Fradkin-Tseytlin (FT) term, which describes how the dilaton $\Phi$ couples to the worldsheet curvature $\mathcal{R}[h_\alpha]$. In our case, the background has constant dilaton and, with the two insertions treated as marked points, the worldsheet has an underlying $S^2$ topology, so that $S_{\rm{FT}}=2\Phi_0$ and thus $e^{-S_{\rm{FT}}}=g_s^{-2}$.\footnote{For the induced metric \eqref{eq:inducedmetric}, $\sqrt{h}\equiv \vert\mu\vert\sin\theta$. For the minimal wrapping, $\vert\mu\vert=x$, and the regular and pole parts of the curvature integral in the FT term read
\begin{equation}
\int_{\Sigma\backslash\text{poles}}\sqrt{h}\,\mathcal{R}_h+\int_{\text{poles}}\sqrt{h}\,\mathcal{R}_h=8\pi x+2\times 4\pi(1-x)=8\pi\,,
\end{equation}
from which one indeed finds $S_{\rm{FT}}=2\Phi_0$.} The operator $\mathbb{K}_\alpha$ collectively denotes one-loop kinetic operators for the relevant bosonic/fermionic fluctuation modes associated to a given saddle. The prime refers to the exclusion of possible zero modes in the determinant, which are separately taken into account by the functional $Z_{\text{zero-modes}}$. In Section \ref{sect:oneloop}, we will explain how to deal with this factor in the case of interest concerning a sphere amplitude with two (conjugate) twisted insertions by using collective coordinates (see also Appendix \ref{sect:collective}).

To perform the computation of the appropriate amplitude, we will impose the static gauge condition on the fluctuations. The factor $C^{(2)}$, or more generally $C^{(\chi)}$, parametrises the residual normalisation which relates the static gauge-fixed string measure to the canonically normalised fluctuation measure \cite{Drukker:2000ep}. As per \cite{Gautason:2023igo}, we assume that this normalisation should be universal at fixed Euler number $\chi$ and choice of regularisation scheme. Motivated by their ABJM orbifold example, we conjecture that for the minimally wrapped solution
\begin{equation}\label{eq:C2}
C^{(\chi)}\sim \mathrm{A}(x)^{\chi/2}\,,\qquad C^{(2)}=\frac{\mathrm{A}(x)}{8\pi^2}=\frac{x\sqrt{\lambda}}{4\pi^2}\,.
\end{equation}
At fixed $x$, this is consistent with the $T^{\chi/ 2}$ scaling proposed for the string prefactor in \cite{Giombi:2020mhz}, while the additional twist dependence is conjectural, but is natural from the value of the classical area of the surface (cf. \eqref{eq:Scl}).

Suppose we are interested in computing \eqref{eq:oneloopZ} in the case of no insertions, that is, a sphere vacuum amplitude. In this case, the worldsheet is an unpunctured $S^2$, where every closed loop is contractible, so $\pi_1(S^2)=\{e\}$. The only allowed holonomy representation is therefore the trivial one, that is, $\rho:\pi_1(S^2)\to\{e\}$. According to \eqref{eq:oneloopZ}, in the semiclassical approximation, this vacuum amplitude should therefore receive contributions only from saddles whose embeddings admit lifts to single-valued maps from $S^2$ into AdS$_5\times S^5$. In terms of the class of saddles in \eqref{eq:embeddedsoln}, single-valuedness under a full period of $\sigma$ requires the winding parameter $\mu$ to be an integer. Hence, the only contributing saddles to this vacuum amplitude should have twist-independent classical actions.

The saddle of \eqref{eq:embeddedsoln} satisfies instead the monodromy conditions imposed by the insertion of two conjugate twisted vertex operators $V_{n_{1,2}}$ (at $\zeta_{1,2}=0,\infty$ respectively), and should thus be regarded as a candidate saddle in the semiclassical expansion of \eqref{eq:oneloopZ} with two insertions. In this case, the worldsheet is the twice-punctured sphere $\widetilde{\Sigma}=S^2\backslash\{0,\infty\}$, with $\pi_1(\widetilde{\Sigma})=\langle s_1,s_2\vert\,s_1s_2=1\rangle\simeq\mathbb{Z}$, where $s_{1,2}$ encircle the insertion points $\zeta_{1,2}$ in an anti-clockwise manner. The twist labels $n_{1,2}$ of the vertex operators dictate the allowed holonomies, which we take to be $\rho(s_{1,2})=\Gamma_L^{n_{1,2}}$ around $\zeta_{1,2}$, respectively. The selection rule enforced by $\pi_1$ thus requires that $n_1+n_2=0\mod L$, else the amplitude vanishes. This condition is readily satisfied by the two-point function with conjugate insertions, where $n_1=n$ and $n_2=L-n$. This then uniquely specifies a choice of holonomy representation $\rho_n$, defined by $\rho_n(s_1)=\Gamma_L^{n}$ and $\rho_n(s_2)=\rho_n(s_1)^{-1}=\Gamma_L^{-n}$, so that the sum over allowed representations in \eqref{eq:oneloopZ} collapses to a single term. The sum over allowed saddles in $\mathcal{F}_{\rho_n}$, however, remains. In terms of \eqref{eq:embeddedsoln}, it corresponds to including the two winding towers of higher-instanton (multi-wound) solutions parametrised by absolute values
\begin{equation}
    \vert\mu\vert=\frac{n}{L}+\mathrm{r}\,,\qquad \vert\mu\vert=1-\frac nL+\mathrm{r}\,,\qquad \mathrm{r}\in\mathbb{Z}_{\geq 0}\,.
\end{equation}
The exponential suppression of the leading non-perturbative, strong coupling corrections in \eqref{eq:localisationresult} is reproduced by considering the smallest of the two $\rm{r}=0$ windings, namely $x=\min(\frac nL,1-\frac nL)$. Higher wrapping sectors with $\mathrm{r}\neq 0$ belong to the twisted sectors specified by $x$, but increase the value of the classical action by $2\mathrm{r}\sqrt\lambda$.

The above interpretation is consistent with the absence of twist-dependent, non-perturbative, strong coupling corrections to the quiver free energy and half-BPS circular Wilson loop at leading order in large $N$ (cf. \eqref{eq:freenergy} and \eqref{eq:WLvev}). Their leading worldsheet topologies are simply connected (a sphere with no insertions and a disk with the standard Wilson loop boundary condition, respectively) and thus should exclude saddles such as \eqref{eq:embeddedsoln} with non-trivial monodromies, in the absence of additional twist insertions. At genus one (i.e. at first non-planar order), however, the torus or the disk with one handle support non-contractible cycles on which a holonomy representation can be non-trivial without the need for external twisted insertions. We will comment on how the saddle \eqref{eq:embeddedsoln} may contribute to the genus one non-perturbative corrections to the free energy in Section \ref{sect:3}.

\subsection{One-loop quantisation of the worldsheet instanton}\label{sect:oneloop}
The aim of this section is to compute the one-loop, genus zero amplitude with two conjugate twisted vertex operator insertions described in \eqref{eq:oneloopZ}, expanded around the classical solution \eqref{eq:saddle}. This is the quantity that should give rise to the non-perturbative, strong coupling corrections to the two-point correlator \eqref{eq:localisationresult} from the string theory side. 

To deal with the fluctuation problem, note that $S^2/\mathbb{Z}_L$ has two tangential directions inside $S^5/\mathbb{Z}_L$ and eight normal directions in AdS$_5\times S^5/\mathbb{Z}_L$ (5 along AdS$_5$, one along Im$(z_3)$ and two real directions along the complex $z_2$ coordinate). We will denote their fluctuations, respectively, by $\tilde{x}^A$ ($A\in\{0,1,\dots,4\}$), $y$ and $v_{1,2}$. The computation of the bosonic fluctuation spectrum is relegated to Appendix \ref{sect:bosonicfluct}, with the relevant results collected in Table \ref{tab:1}.
\begin{table}[htbp]
\centering
\begin{tabular}{|c c c c|}
\hline
Fluctuation & Multiplicity & $M_B^2$ & $\lambda_B$ \\
\hline\hline
\rule[-1.2ex]{0pt}{5ex}
$\tilde{x}^{A}$ & $5$ & $0$ &
$\displaystyle
\left(j+\frac{|r|}{x}\right)
\left(j+\frac{|r|}{x}+1\right)$ \\
\rule[-1.2ex]{0pt}{5ex}
$y$ & $1$ & $-2$ &
$\displaystyle
\left(j+\frac{|r|}{x}-1\right)
\left(j+\frac{|r|}{x}+2\right)$ \\
\rule[-1.2ex]{0pt}{5ex}
$v=v_1+iv_2$ & $2$ & $-2$ &
$\displaystyle
\left(j+\left|\frac{r}{x}-1\right|-1\right)
\left(j+\left|\frac{r}{x}-1\right|+2\right)$ \\[6pt]
\hline
\end{tabular}
\caption{Summary of the bosonic fluctuation spectrum. Eigenvalues are given in terms of $j\in\mathbb{Z}_{\geq0}$, $r\in\mathbb{Z}$, and $x\in(0,\tfrac12]$ for the minimal winding branch $\mu=x$.}
\label{tab:1}
\end{table}
For $0<x<\frac{1}{2}$, one finds a total of eight zero modes and a negative mode. Five come from AdS$_5$ fluctuations at $j=r=0$ and are constant, corresponding to the five position moduli along the AdS$_5$ directions. The fluctuation along the Im$(z_3)$ direction features a zero mode of the form $y=\cos\theta$ when $j=1$ and $r=0$, corresponding to the U$(1)_r$ rotation $z_3\to e^{i\psi_0}z_3$. Together with the five AdS$_5$ translations, these furnish the `centre of mass' coordinates of a twisted state on AdS$_5\times S^1$. The $y$ fluctuation also features a constant negative mode with $\lambda_B=-2$ for $j=r=0$. The complex fluctuation $v$ supplies the remaining two real zero modes, which occur at $j=r=0$, and correspond to the two real coefficients $c_i$ of $v=(c_1+ic_2)\sin\theta e^{-ix\sigma}$. They may be interpreted as the SU$(2)_R$ rotation mixing $z_1$ and $\bar{z}_2$. At the special point $x=\frac{1}{2}$, $v$ develops two additional zero modes when $j=0$ and $r=1$, which take the form $v=(c_3+ic_4)\sin\theta\,e^{i \frac\sigma 2}$. For the $L=2$ quiver, these may be interpreted as generating an additional SU$(2)_{\rm{L}}$ flavour symmetry factor of the gauge theory, which rotates the two bifundamental hypermultiplets into each other. Moreover, for even $L$, the middle twisted sectors `see' this symmetry enhancement even if it is not present in the respective quiver gauge theories for $L>2$.

The details on the computation of the fermionic fluctuation spectrum are likewise relegated to Appendix \ref{sect:fermionicspectrum}. Overall, one finds the eight-fold degenerate two-component real fermionic fluctuation $\psi_{\alpha,\pm}$ with
\begin{equation}\label{eq:fermionicevalues}
M_F^2=-1\,,\qquad \lambda_{F}^{\pm,s}=\pm\sqrt{\left(j+\left\vert\frac{r}{x}-\frac{s}{2}\right\vert+\frac{1}{2}\right)^2-1}\,,\qquad  s=\pm1\,,\quad j\in\mathbb{Z}_{\geq 0}\,,\quad r\in\mathbb{Z}\,.
\end{equation}
For $0<x<\frac{1}{2}$, there are eight fermionic zero modes occurring at $j=r=0$, with no additional zero modes for $x=\frac12$. To see this, note that for $r\neq 0$, $\frac{\vert r\mp\frac x2\vert}{x}\geq \frac{1}{x}-\frac{1}{2}\geq \frac 32$, so there are no further fermionic zero modes beyond $r=0$.

We now need to compute the determinant in \eqref{eq:oneloopZ}. Given the multiplicities of the fluctuation spectrum detailed above, we have that
\begin{equation}\begin{split}
&\log\left\vert(\text{Sdet}'\mathbb{K})^{-1/2}\right\vert=4\log\vert\text{det}'\widetilde{\mathcal{D}}_F\vert-\frac{5}{2}\log\text{det}'(\mathcal{K}_{\rm{AdS_5}})-\frac{1}{2}\log\vert\text{det}'(\mathcal{K}_y)\vert-\log\vert\text{det}'(\mathcal{K}_v)\vert\,,\\
&\mathcal{K}_{\rm{AdS_5}}=-\Delta_h\,,\qquad \mathcal{K}_{y}=-\Delta_h-2\,,\qquad \mathcal{K}_v=-\Delta_h-2\,,
\end{split}\end{equation}
where the definition of the scalar Laplacian $\Delta_h$ is given in \eqref{eq:scalarLaplacian}. Let us first focus on the $r=0$ sector, where, using the results in Table \ref{tab:1} and \eqref{eq:fermionicevalues}, one finds the divergent expression
\begin{equation}\label{eq:divergentpart}
(\text{Sdet}'\mathbb{K})^{-1/2}\bigg\vert_{r=0}=    \frac{\left(2\prod_{j=1}^{\infty}j(j+2)\right)^4}{\left(\prod_{j=1}^{\infty}j(j+1)\right)^{5/2}\sqrt{-2\prod_{j=2}^{\infty}(j-1)(j+2)}\prod_{j=1}^{\infty}j(j+3)}\,.
\end{equation}
The origin of the factor of $2^4$ in the fermionic numerator is discussed at the end of Appendix \ref{sect:fermionicspectrum}. The above may be regularised by using the standard $\zeta$-function regularisation prescription
\begin{equation}
    \prod_{j=0}^{\infty}\,(j+a)=\frac{\sqrt{2\pi}}{\Gamma(a)}\,,
\end{equation}
to give an overall contribution equal to
\begin{equation}
(\text{Sdet}'\mathbb{K})^{-1/2}\bigg\vert_{r=0}= -i6\sqrt{3}\,.  
\end{equation}
To deal with the $r\neq 0$ sector, it is convenient to pair the angular momenta as $r=\pm p$ with $q=\frac{p}{x}>2$ if $p\in\mathbb{Z}_{\geq 1}$. For $0<x<\frac12$, one then finds the following infinite product over $j$
\begin{equation}
(\text{Sdet}'\mathbb{K})^{-1/2}\bigg\vert_{r=\pm p}=\prod_{j=0}^{\infty} \frac{(j+q-1)^3(j+q+2)^3}{(j+q-2)(j+q)^2(j+q+1)^2(j+q+3)}=\frac{(p+2x)(p-x)^2}{(p-2x)(p+x)^2}\,,
\end{equation}
which is absolutely convergent for any given value of $p\in\mathbb{Z}_{\geq 1}$. Performing the product over all values of $p$ then gives
\begin{equation}
\prod_{p=1}^{\infty}(\text{Sdet}'\mathbb{K})^{-1/2}\bigg\vert_{r=\pm p}=\frac{\Gamma(1-2x)\Gamma(1+x)^2}{\Gamma(1+2x)\Gamma(1-x)^2}= x\frac{ 2^{-4x}\Gamma(x)\Gamma(\frac12-x)}{\Gamma(1-x)\Gamma(\frac 12+x)}=S(x)\,,
\end{equation}
which precisely reproduces the twist-dependent factor appearing in \eqref{eq:ratio}. Combining the results for $r=0$ and $r=\pm p$, together with \eqref{eq:Scl}, one finds
\begin{equation}\label{eq:xdet}
e^{-S_{\rm{cl}}}(\text{Sdet}'\mathbb{K})^{-1/2}= -i 6\sqrt{3}\,x\frac{2^{-4x}\Gamma(x)\Gamma(\frac{1}{2}-x)}{\Gamma(1-x)\Gamma(\frac12+x)}\,e^{-2x\sqrt{\lambda}}\,,\qquad 0<x<\frac 12\,.
\end{equation}
The half-twist case may be obtained after carefully accounting for the divergences in the quantity \eqref{eq:stokes} at $x=\frac12$. Doing so, one similarly finds
\begin{equation}\label{eq:12det}
    e^{-S_{\rm{cl}}}(\text{Sdet}'\mathbb{K})^{-1/2}=-i9\sqrt{3}\,e^{-\sqrt{\lambda}}\,,\qquad x=\frac12\,.
\end{equation}
We now propose a refinement of the quantity \eqref{eq:oneloopZ}, which reads
\begin{equation}\label{eq:schematicA2}
\mathcal{A}^{(0)}_2(x)\simeq \frac{g_s^{-2}}{L}e^{-S_{\rm{cl}}}C^{(2)}(\text{Sdet}'\mathbb{K})^{-1/2}z_{x}^2\int\dd\mu_B\int\dd\mu_F\,\langle V_{n,k}(\vec{y}_1;0)V_{n,k}^{\dagger}(\vec{y}_2;\infty)\rangle\,,
\end{equation}
where the vertex operator $V_{n,k}(\vec{y}_i;\zeta_i)$ is inserted at a point $\zeta_i$ on the punctured worldsheet and $\vec{y}_i$ denote the AdS$_5$ boundary sources of the external states (see Figure \ref{fig:2}). The correlator should be evaluated around the classical solution \eqref{eq:embeddedsoln}, with the values of $e^{-S_{\rm{cl}}}(\text{Sdet}'\mathbb{K})^{-1/2}$ as given in \eqref{eq:xdet} and \eqref{eq:12det}. Motivated by the treatment of conical points in \cite{Gautason:2023igo}, we also allow for a residual, twist-dependent local factor $z_x$ at each insertion point after having extracted the fluctuation determinant on $S^2/\mathbb{Z}_L$. In our prescription, this factor accounts for the coupling of the twisted insertions to the worldsheet, encoding the choice of external state within a given twisted sector. A priori, this factor may be computed directly in string theory by evaluating the normalised twisted vertex operator insertion at the conical tips. Insisting on a match to the field theory prediction in \eqref{eq:localisationresult}, however, allows us to fix a specific product involving $z_x$ (see \eqref{eq:matchingcondition}).

In writing \eqref{eq:schematicA2}, we have also dealt with the zero mode functional of \eqref{eq:oneloopZ} by replacing it with integrals over the eight bosonic $(\xi^i=\{x_0^A,\psi_0,c_1,c_2\})$ and eight fermionic $(\eta^i)$ collective coordinates. Their measures are given, respectively, by
\begin{equation}\label{eq:collectivemeasures}
\dd\mu_B=\frac{2}{3\sqrt{3}}\left(\frac{\mathrm{A}(x)}{2\pi}\right)^4\,\dd\text{vol}_{\rm{AdS_5}}(x_0^A)\dd\psi_0\dd^2\Omega\,,\qquad \dd\mu_F=\mathrm{A}(x)^{-4}\dd^8\eta\,,
\end{equation}
where $\mathrm{A}(x)=2x\sqrt{\lambda}$ (cf. \eqref{eq:Scl}) and we have defined the $\mathbb{CP}^1$ measure and normalisation as
\begin{equation}\label{eq:CP1measure}
\dd^2\Omega\equiv \frac{\dd c_1\dd c_2}{(1+c_1^2+c_2^2)^2},\qquad\int_{\mathbb{CP}^1}\dd^2\Omega=\pi\,.
\end{equation} 
Further details regarding this computation are given in Appendix \ref{sect:collective}. Combining the above with \eqref{eq:xdet}, one then finds that, for $0<x<\frac 12$,
\begin{equation}\begin{split}\label{eq:xresult}
&\mathcal{A}_2^{(0)}(x)=-i\frac{4}{\sqrt{\lambda}}\frac{2^{-4x}\Gamma(x)\Gamma(\frac 12-x)}{\Gamma(1-x)\Gamma(\frac 12+x)}e^{-2x\sqrt{\lambda}}\,\hat{\mathrm{f}}_x\int \dd\text{vol}_{\rm{AdS_5}}(x_0^A)\int\dd\psi_0\int\dd^2\Omega\int\dd^8\eta\, \langle V_{n,k}V_{n,k}^{\dagger}\rangle\,,
\end{split}\end{equation}
where we have defined $\hat{\mathrm{f}}_x\equiv\,\frac{1}{L} \frac{\mathrm{A}(x)^2\,z_x^2}{4(2\pi)^6g_s^2}$ by using the relation \eqref{eq:C2}. Remarkably, the Jacobians arising in the collective coordinate measures cancel exactly the $\sqrt{3}$ numerical factor of \eqref{eq:xdet} to produce the correct factor of $4$ seen in \eqref{eq:localisationresult}.

For the case of $x=\frac12$, one has two additional bosonic zero modes (cf. Table \ref{tab:1}). These modify the corresponding collective coordinate measure into
\begin{equation}
 \dd\mu_B^{x=\frac 12}=\frac{4}{9\sqrt{3}} \left(\frac{\mathrm{A}(\tfrac12)}{2\pi}\right)^5\dd\mathrm{vol}_{\rm{AdS}_5}(x_0^A)\dd\psi_0\dd^2\Omega\dd^2\widetilde{\Omega}\,,
\end{equation}
where the additional $\mathbb{CP}^1$ measure, $\dd^2\widetilde{\Omega}$, and normalisation are defined exactly as in \eqref{eq:CP1measure} but in terms of $c_{3,4}$. The fermionic measure remains the same as in \eqref{eq:collectivemeasures}, in line with the zero mode spectrum found in \eqref{eq:fermionicevalues}. Explicit details on the computation of the above measure are likewise relegated to Appendix \ref{sect:collective}. Using the result in \eqref{eq:12det}, one now finds that \eqref{eq:schematicA2} becomes, for $x=\tfrac12$,
\begin{equation}\label{eq:12result}
\mathcal{A}_2^{(0)}(\tfrac12)=-i4 e^{-\sqrt{\lambda}}\,\hat{\mathrm{f}}_{\frac 12}\int \dd\text{vol}_{\rm{AdS_5}}(x_0^A)\int\dd\psi_0\int\dd^2\Omega\int\dd^2\widetilde{\Omega}\int\dd^8\eta\, \langle V_{\frac L2,k}V_{\frac L2,k}^{\dagger}\rangle\,,\quad \hat{\mathrm{f}}_\frac12\equiv \frac{1}{L}\frac{\mathrm{A}(\frac12)^2\,z_{1/2}^2}{2(2\pi)^7g_s^2}\,,
\end{equation}
where, again, we have used the value of $C^{(2)}$ in \eqref{eq:C2}. Aside from producing the appropriate numerical factor of $4$ seen in \eqref{eq:L2localisationresult}, the combination of bosonic and fermionic Jacobians now supplies a non-trivial power of the (effective) string tension $T\sim\sqrt{\lambda}$, which explains the additional factor of $\sqrt{\lambda}$ in \eqref{eq:L2localisationresult} relative to the generic twist result $\eqref{eq:localisationresult}$.\footnote{See \cite{Tseytlin:2026dhy} for another recent example where the collective coordinate Jacobians supply additional tension-dependent factors to the quartic vertex of the M2-brane action.}

With the boundary insertion points held fixed, the transformations generating the AdS$_5$ and fermionic collective coordinates do not, in general, preserve the product of the two vertex operators. The corresponding integrations therefore require explicit knowledge of the dependence of the vertex operators on the bulk position and of how their product saturates the eight fermionic zero modes. As we now argue, the symmetries generating the $\mathbb{CP}^1$ and $S^1$ `compact' collective coordinates preserve both the product of the two vertex operators and the fluctuation measure, allowing the corresponding integrals to be replaced by the volumes of their respective moduli spaces.

For generic twist, the collective coordinates $c_{1,2}$ parametrise a $\mathbb{CP}^1$ describing the space of saddle orientations in the $\mathbb{C}^2/\mathbb{Z}_L$ directions transverse to the orbifold fixed $S^1$. At fixed values of $x_0^A$ and $\psi_0$, two such saddle orientations are related by an SU$(2)_{\rm{R}}$ rotation of the doublet $(z_1,\bar{z}_2)^{\mathsf{T}}$. Since the orbifold generator acts on this doublet by the overall phase $(z_1,\bar{z}_2)^{\mathsf{T}}\to e^{i\frac{2\pi}{L}}(z_1,\bar{z}_2)^{\mathsf{T}}$, these rotations preserve the twisted boundary conditions. Moreover, they leave $z_3$ unchanged and hence fix both tips of the orbifolded two-sphere to $z_3=\pm e^{i\psi_0}$, respectively. In the six-dimensional effective action picture, the states dual to $T_{n,k}$ in \eqref{eq:operators} are KK modes of a linear combination of the wrapped $B_2$ and $C_2$ scalars, both of which live in the singlet representation of SU$(2)_{\rm{R}}$ \cite{Oz:1998hr, Gukov:1998kk, Kachru:1998ys}. One may thus rotate a given saddle in an orientation with $c_{1,2}\neq 0$ to its `representative' with $c_{1,2}=0$, transporting the fermionic zero modes by the same rotation. Since this rotation preserves the vertex insertions and fluctuation measure, we obtain
\begin{equation}
\int_{\mathbb{CP}^1}\dd^2\Omega\int\dd^8\eta\,\braket{V_{n,k}V_{n,k}^{\dagger}}_{c} =\pi\int\dd^8\eta\,\braket{V_{n,k}V_{n,k}^{\dagger}}_{c=0}\,,\qquad 0<x<\frac 12\,,
\end{equation}
where we have used the normalisation of the $\mathbb{CP}^1$ volume in \eqref{eq:CP1measure}. At half-twist, the integral over the extra collective coordinates $c_{3,4}$, which parametrise the additional orientation $\mathbb{CP}^1$ (see remarks around \eqref{eq:12measure}) is dealt with in the same way, after noting that the dual KK modes are in the $(\mathbf{1},\mathbf{1})$ representation of $\mathrm{SU}(2)_{\mathrm{R}}\times\mathrm{SU}(2)_{\mathrm{L}}$ of the enlarged symmetry group \cite{Oz:1998hr, Douglas:1996sw}. Performing the integral over $\dd^2\widetilde\Omega$ thus supplies an additional factor of $\pi$ at $x=\frac 12$. 

The integral over the remaining compact collective coordinate, $\psi_0$, admits a similar treatment. In this case, the corresponding U$(1)_r$ rotation moves both tips simultaneously along the fixed $S^1$. Since the external operators $T_{n,k}$ carry opposite U$(1)_r$ charges, the corresponding vertex operators carry opposite circle momenta on $S^1$. Their product is therefore invariant under this action, and one may thus rotate a given saddle with $\psi_0\neq0$ to its $\psi_0=0$ representative, with the tips lying at antipodal points $0$ and $\pi$, respectively. This then gives
\begin{equation}\label{eq:collectiveS1int}
\int_0^{2\pi}\dd\psi_0\int\dd^8\,\eta\braket{V_{n,k}V^{\dagger}_{n,k}}_{\psi_0}=2\pi\int\dd^8\eta\,\braket{V_{n,k}V_{n,k}^{\dagger}}_{\psi_0=0}\,,\qquad 0<x\leq\frac12\,.
\end{equation}
After these simplifications, the arbitrary and half-twist contributions to \eqref{eq:schematicA2} now read, respectively
\begin{equation}\label{eq:piresults}
\mathcal{A}_{2}^{(0)}(x)\simeq\begin{dcases} -i\frac{4}{\sqrt{\lambda}}\frac{2^{-4x}\Gamma(x)\Gamma(\frac 12-x)}{\Gamma(1-x)\Gamma(\frac 12+x)}e^{-2x\sqrt{\lambda}}\,\mathrm{f}_x\int \dd\text{vol}_{\rm{AdS_5}}(x_0^A)\int\dd^8\eta\, \langle V_{n,k}V_{n,k}^{\dagger}\rangle\,,\;\;0<x<\frac12\,,\\
-i4 e^{-\sqrt{\lambda}}\,\mathrm{f}_{\frac 12}\int \dd\text{vol}_{\rm{AdS_5}}(x_0^A)\int\dd^8\eta\, \langle V_{\frac L2,k}V_{\frac L2,k}^{\dagger}\rangle\,,\;\;x=\frac12\,,
\end{dcases}\end{equation}
where, after performing the compact integrations over $\mathbb{CP}^1$ and $S^1$, and using the definition of $\mathrm{A}(x)$ in \eqref{eq:Scl}, both twist regimes now admit the common prefactor
\begin{equation}\label{eq:fdef}
    \mathrm{f}_x\equiv\, \frac{2\pi}{L}\frac{\lambda\,z_x^2x^2}{2(2\pi)^5g_s^2}\,,\qquad 0<x\leq \frac 12\,.
\end{equation}
Note that we have also included the factor of $\frac{2\pi}{L}$ from \eqref{eq:collectiveS1int} and \eqref{eq:schematicA2}, respectively, but have separated it inside $\mathrm{f}_x$ for later convenience. 
\subsection{Matching to localisation}\label{sect:24}
In order to properly compare \eqref{eq:piresults} with the leading, non-perturbative strong coupling corrections to the twisted two-point function at fixed twist and operator dimension (i.e. with \eqref{eq:localisationresult} and \eqref{eq:L2localisationresult}), one must divide this quantity by the corresponding normalisation entering the perturbative two-point function computed with the same twisted sources (cf. \eqref{eq:ratio}). So far, our computation correctly reproduces the classical exponents, the factor \eqref{eq:stokes} and the additional suppression by $\lambda^{-1/2}$ at arbitrary twist values ($x\neq\frac 12$) observed in the field theory prediction. It does not yet, however, explain the origin of the $k$-dependent terms in \eqref{eq:localisationresult}. We comment on how to make progress in understanding the string theory origin of these factors.

We collect this perturbative normalisation into the quantity $\mathrm{G}^{\rm{pert}}_{n,k}$ and identify two relevant factors that reproduce the correct structure in \eqref{eq:localisationresult}. The first is the overall kinetic normalisation, which is fixed by the six-dimensional action on AdS$_5\times S^1$ governing the effective dynamics of the twisted scalar modes dual to operators $T_{n,k}$ in \eqref{eq:operators}. The second concerns the normalisation of the external AdS$_5\times S^1$ profiles of these twisted modes. In the instanton contribution, each vertex couples linearly to the corresponding bulk perturbation, while in the perturbative two-point function, the coefficient entering $\mathrm{G}_{n,k}^{\rm{pert}}$ is determined by the quadratic term in the two sourced profiles featured in the renormalised on-shell action. We examine these factors in turn and identify how they organise into the $k$-dependent contribution to \eqref{eq:localisationresult}.

Let us first, however, note that for even $L$, one may compute the ratio between the leading, non-perturbative corrections to the twisted correlators at arbitrary twist $(x\neq\frac12)$ and half-twist from the expressions in \eqref{eq:piresults}. It reads\footnote{A priori, there should also be a factor corresponding to the ratio of perturbative denominators $\mathrm{G}_{\frac L2,k}^{\rm{pert}}/\mathrm{G}_{n,k}^{\rm{pert}}$. This factor cancels in \eqref{eq:stringratio} and \eqref{eq:twistratio} since we choose to rescale the twisted fields by $(\sqrt{2}\sin(\frac{\pi n}{L}))^{-1}$ (see further remarks in Footnote \ref{fn:1}). This rescaling ensures every twisted sector has the same kinetic coefficient at the level of its 6d effective action, so at fixed $k$ and to leading supergravity order $\mathrm G^{\rm pert}_{n,k}=\mathrm G^{\rm pert}_{L/2,k}$, consequently dropping out of \eqref{eq:stringratio} and \eqref{eq:twistratio}.}
\begin{equation}\label{eq:stringratio}
 \frac{\mathcal{A}_2^{(0)}(x)}{\mathcal{A}_2^{(0)}(\tfrac12)}= \frac{2^{-4x}\Gamma(x)\Gamma(\frac12-x)}{\Gamma(1-x)\Gamma(\frac12+x)}\frac{e^{-(2x-1)\sqrt{\lambda}}}{\sqrt{\lambda}}\frac{z_x^2x^2\mathcal{I}_k(x)}{z_\frac12^2(\tfrac12)^2\mathcal{I}_{k}(\frac12)}\,,
\end{equation}
where we have defined the quantity
\begin{equation}
  \mathcal{I}_k(x)\equiv\int \dd\text{vol}_{\rm{AdS_5}}(x_0^A)\int\dd^8\eta\, \langle V_{n,k}V_{n,k}^{\dagger}\rangle\,,\qquad 0<x\leq \frac12\,.
\end{equation}
While we are not able to completely specify the residual, twist-dependent factor $z_x$ associated with each insertion point on the worldsheet unlike in \cite{Gautason:2023igo}, we can, however, compare the field theory prediction \eqref{eq:invariantratios} to \eqref{eq:stringratio}, allowing to instead unambiguously fix
\begin{equation}\label{eq:twistratio}
    \frac{z_x^2x^2\mathcal{I}_k(x)}{z_{\frac12}^2(\tfrac 12)^2\mathcal{I}_k(\frac 12)}=1\,,
\end{equation}
to leading order in the strong coupling expansion. Using this fact and comparing \eqref{eq:piresults} to the coefficient of the relative correction in \eqref{eq:localisationresult} then gives the matching condition
\begin{equation}\label{eq:matchingcondition}
z_x^2x^2\,\frac{2\pi}{L}\frac{\mathcal{I}_k(x)}{\mathrm{G}^{\rm{pert}}_{n,k}}=-\frac{2(2\pi)^5g_s^2}{\lambda}(-1)^k(k-1)\,,
\end{equation}
where we have now included the factor of $\frac{2\pi}{L}$ present in \eqref{eq:fdef} and the perturbative normalisation coefficient $\mathrm{G}^{\rm{pert}}_{n,k}$, which are absent from the ratio \eqref{eq:twistratio}. We will remain agnostic about the precise value of $z_x$ and focus on how the ratio $\mathcal{I}_k(x)/\mathrm{G}_{n,k}^{\rm{pert}}$ accounts for the structure of the RHS in the above.\footnote{In \cite{Gautason:2023igo}, a factor of $z_{1/r}=r^{3/2}$ was assigned to each conical tip of the $\mathbb{CP}^1/\mathbb{Z}_r$ worldsheet in the ABJM orbifold example considered there. Adopting their prescription for the present computation would mean $z_x=x^{-3/2}$ and give $z_x^2x^2=x^{-1}$, which in turn would imply that $\mathcal{I}_k(x)\propto x$. There is, a priori, no reason for the prescription of \cite{Gautason:2023igo} to carry over to our example. The observable computed there contains no external twisted vertices, and its dimensionless fluctuation determinant coincides with that of the unorbifolded (ABJM) saddle. This is in contrast to what is done here, where the amplitude contains two twisted vertex insertions and the one-loop spectrum incorporates the twisted boundary conditions.} 

At leading order in $\alpha'$, the twisted scalars propagate on the six-dimensional AdS$_5\times S^1$ fixed locus of the orbifold action (cf. \eqref{eq:ZLaction}), whose transverse space may be modelled by $\mathbb{C}^2/\mathbb{Z}_L$. To obtain the normalisation entering the effective action, we begin by isolating the terms in the leading ten-dimensional type IIB supergravity action which depend on the two-forms $B_2$ and $C_2$, namely
\begin{equation}
    S_{10}=\frac{1}{2\kappa_{10}^2}\left[\frac{1}{2\cdot 3!}\int \dd^{10}x\,\sqrt{g_{10}}\,\left(\vert\dd B_2\vert^2+\vert\dd C_2\vert^2\right)-4\int C_4\wedge\dd B_2\wedge \dd C_2\right]+\dots\,,
\end{equation}
where the dots collectively denote leading terms not involving $B_2/C_2$ fields and higher-derivative corrections. We have defined $2\kappa_{10}^2\equiv (2\pi)^7g_s^2(\alpha')^4$ and $g_{10}$ refers to the metric on AdS$_5\times S^1\times\mathbb{C}^2/\mathbb{Z}_L$. 

To perform the reduction to 6d, we follow \cite{Billo:2022fnb} and decompose the ten-dimensional two-forms in a basis of normalisable, anti-self-dual two-forms $\omega_i$ on the Gibbons--Hawking (GH$_L$) resolution of the transverse $\mathbb{C}^2/\mathbb{Z}_L$. These read
\begin{equation}
    B_2=(2\pi\alpha')\sum_{i=1}^{L-1} \hat{b}_i\,\omega_i\,,\qquad C_2=(2\pi\alpha')\sum_{i=1}^{L-1}\hat{c}_i\,\omega_i\,,
\end{equation}
where the index $i$ labels a given two-cycle $e_i$ on the resolved geometry. In this basis, the two-forms obey \cite{Gukov:1998kk, Billo:2022fnb, Martinez:2025jjq}
\begin{equation}\label{eq:GHL}
\int_{\mathrm{GH}_L}\omega_i\wedge\star\omega_j=\min\{i,j\}-\frac{ij}{L}\,,\qquad \int_{e_i}\omega_j=\delta_{ij}\,.
\end{equation}
Integrating over the transverse GH$_L$ space and changing into the `twist' basis of \cite{Billo:2022fnb} (where $\hat{b}_i\to b_n$ and similarly for $\hat{c}_i$ - see (5.12) there for further details), the normalisation entering the resulting effective action on AdS$_5\times S^1$ reads\footnote{\label{fn:1}While the power of $\lambda$ in \eqref{eq:6dnormalisation} is universal, the accompanying power of $2\pi$ depends on the precise normalisation of the twisted modes, and should be compensated by that of the vertex operators. Suppose we decompose the 10d fields instead as in \cite{Martinez:2025jjq}, namely $B_2=(4\pi^2\alpha')\sum_i \vartheta_i\omega_i$ (and similarly for $C_2$). A priori, this results in a different normalisation of the effective six-dimensional action equal to $\frac{\lambda}{(2\pi)^3g_s^2}$. The decompositions in \cite{Billo:2022fnb, Martinez:2025jjq} are related by an overall normalisation of the twisted modes $\hat{b}_i=2\pi\vartheta_i$. Since a vertex operator is a linear response to its source, we therefore have that $V_\vartheta=2\pi V_{\hat{b}}$. The pair of vertex operators and perturbative kinetic coefficient then transform by the same factor, leaving the relative contribution to \eqref{eq:matchingcondition} independent on the chosen normalisation of the twisted modes and equal to \eqref{eq:I1}. This also explains why we don't include the $\frac{1}{2\sin^2(\frac{\pi n}{L})}$ factor that arises from rewriting the effective action in the `twist' basis of \cite{Billo:2022fnb}. It is absorbed into the normalisation of the twisted scalars, so that each rescaled scalar has kinetic coefficient equal to $(2L\kappa_6^2)^{-1}$.}
\begin{equation}\label{eq:6dnormalisation}
   \frac{1}{L}\frac{1}{2\kappa_6^2}\equiv \frac{1}{L}\frac{(2\pi\alpha')^2}{2\kappa_{10}^2}=\frac{\lambda}{L(2\pi)^5g_s^2}\,,
\end{equation}
where we assumed unit AdS radius. In particular, when combined with the factor of $\frac 1L$ in \eqref{eq:matchingcondition}, it explains the origin of the required coupling-dependent prefactor in the RHS of \eqref{eq:matchingcondition} up to a factor of $2$. Namely, we have that
\begin{equation}\label{eq:I1}
   \frac{1}{L}\times 2L\kappa_6^2=\frac{(2\pi)^5g_s^2}{\lambda}\,.
\end{equation}

A first-principles derivation of the full $k$-dependence in \eqref{eq:matchingcondition} would require knowledge of the precise form of the vertex operators $V_{n,k}$ entering the amplitude \eqref{eq:schematicA2}. While this is currently beyond reach, we find that the six-dimensional profile of the AdS$_5\times S^1$ modes allows us to identify possible \(k\)-dependent contributions to the ratio $\mathcal{I}_k(x)/\mathrm{G}^{\rm{pert}}_{n,k}$, matching the observed structure in \eqref{eq:localisationresult}.

To construct these profiles, we parametrise the (unit radius) AdS$_5$ metric in Euclidean Poincaré coordinates as
\begin{equation}
    \dd s^2_{\rm{AdS}_5}=\frac{\dd z^2+\dd \vec{y}\cdot\dd \vec{y}}{z^2}\,,\qquad z>0\,, \qquad \vec{y}\in\mathbb{R}^4\,.
\end{equation}
For a twisted scalar sourced at the AdS$_5$ boundary point $\vec{y}_i$, its AdS$_5\times S^1$ spacetime profile reads
\begin{equation}\label{eq:twistedscalarprofile}
\Phi_{n,k}(z,\vec{y},\psi;\vec{y}_i)= a_k\left[\frac{z}{z^2+\vert \vec{y}-\vec{y}_i\vert^2}\right]^kY_k(\psi)\,,\qquad a_k\equiv \frac{\Gamma(k)}{\pi^2\Gamma(k-2)}=\frac{(k-1)(k-2)}{\pi^2}\,,\qquad k>2\,,
\end{equation}
where $a_k$ is a constant normalising the scalar bulk-to-boundary propagator to a unit point source \cite{Gubser:1998bc, Freedman:1998tz},\footnote{For $k>2$, this constant is fixed by requiring that $\lim_{z\to 0}z^{k-4}a_k\left[\frac{z}{z^2+\vert \vec{y}-\vec{y}_i\vert^2}\right]^k=\delta^{(4)}(\vec{y}-\vec{y}_i)$.} and $Y_k(\psi)$ is a Fourier mode of momentum $k$ along the fixed $S^1\subset S^5/\mathbb{Z}_L$, normalised such that
\begin{equation}\label{eq:FouriermodeS1}
Y_k(\psi)=\frac{e^{ik\psi}}{\sqrt{2\pi}}, \qquad \int_0^{2\pi}\dd\psi\,|Y_k(\psi)|^2=1\, .
\end{equation}
The factor of $(-1)^k$ in \eqref{eq:matchingcondition} arises from combining the $S^1$ harmonics with the factor of $2\pi$ extracted in \eqref{eq:collectiveS1int}. In the perturbative contribution, both external harmonics are evaluated at the same point $\psi$ of the fixed $S^1$. Using \eqref{eq:FouriermodeS1}, we conclude their overlap contributes trivially to $\mathrm{G}^{\rm{pert}}_{n,k}$. On the saddle \eqref{eq:saddle}, however, the two endpoints $z_3(\tau\to\mp\infty,\sigma)$ lie at antipodal points on the fixed $S^1$ (cf. Figure \ref{fig:2}) for all values of the twist. The integral in \eqref{eq:collectiveS1int} over the collective coordinate $\psi_0$ then plays the role of the integral over $S^1$ above. The corresponding Fourier modes then contribute to the instanton amplitude as
\begin{equation}\label{eq:k}
\int_0^{2\pi}\dd\psi_0\,Y_k(\psi_0)Y_k^*(\psi_0+\pi)=2\pi\, Y_k(0)Y^*_k(\pi)=(-1)^k\,,
\end{equation}
where note that the explicit factor of $2\pi$ in \eqref{eq:collectiveS1int} is absorbed entirely by the combined $\frac{1}{2\pi}$ normalisation of the two harmonics, leaving only the antipodal phase.

We now focus on the AdS$_5$ part of \eqref{eq:twistedscalarprofile}. Each vertex operator $V_{n,k}$ couples linearly to the bulk scalar perturbation sourced by its corresponding boundary operator, so for the instanton amplitude, a factor of $a_k^2$ can be extracted from the two insertions (cf. \eqref{eq:twistedscalarprofile}). For the same twisted sources, \cite{Billo:2022fnb} computed the renormalised quadratic scalar action on AdS$_5$ (see also \cite{Freedman:1998tz, DHoker:2002nbb}). The explicit expression for the perturbative coefficient of the AdS twisted two-point function contributing to $\mathrm{G}^{\rm{pert}}_{n,k}$ was found to be
\begin{equation}
    \frac{1}{\pi^2}\frac{\Gamma(k+1)}{\Gamma(k-2)}\frac{2(k-2)}{k}=2(k-2)a_k\,.
\end{equation}
Combining the above with the factor of $a_k^2$ extracted from $\mathcal{I}_k(x)$, the coefficient contributing to $\mathcal{I}_k(x)/\mathrm{G}_{n,k}^{\rm{pert}}$ reads
\begin{equation}\label{eq:k-1}
    \frac{a_k^2}{2(k-2)a_k}=\frac{(k-1)}{2\pi^2}\,,
\end{equation}
which isolates the remaining factor of $(k-1)$ in \eqref{eq:matchingcondition}. 

Combining the common kinetic normalisation \eqref{eq:I1}, antipodal Fourier phase \eqref{eq:k} and external AdS normalisations \eqref{eq:k-1}, we can now write\footnote{Naively, the integral over AdS$_5$ collective coordinates of the product of two AdS scalar profiles is logarithmically divergent, with the divergent factor corresponding to the volume of the non-compact target-space dilatations preserving the two boundary insertion points. Appendix A of \cite{Buchbinder:2011jr} argues that, in conformal gauge, this volume cancels against that of the residual worldsheet dilatations on the twice-punctured sphere. The present saddle is localised to a point in AdS$_5$, so worldsheet reparametrisations leave the AdS$_5$ collective coordinates invariant. Establishing an analogous cancellation in static gauge therefore requires a careful treatment of the corresponding symmetry volumes and associated Jacobians. In view of the analogous cancellation of divergent symmetry volumes in flat-space string two-point amplitudes \cite{Erbin:2019uiz} and the finite localisation prediction, we expect $\mathcal{J}_k(x)$ to be finite upon a consistent gauge-fixing prescription.}
\begin{equation}\label{eq:reducedcondition}
   \frac{2\pi}{L}\frac{\mathcal{I}_k(x)}{\mathrm{G}^{\rm{pert}}_{n,k}}=2\kappa_6^2\frac{(-1)^k(k-1)}{2\pi^2} \mathcal{J}_k(x)\,,\quad \mathcal{J}_k(x)\equiv \int\dd\mathrm{vol}_{\mathrm{AdS}_5}(x_0^A)\int\dd^8\eta\,\braket{\widehat{V}_{n,k}(\vec{y}_1;0)\widehat{V}^{\dagger}_{n,k}(\vec{y}_2;\infty)}\,,
\end{equation}
where the `reduced' vertex operators $\widehat{V}_{n,k}$ entering $\mathcal{J}_k(x)$ are defined as
\begin{equation}
 \widehat{V}_{n,k}(\vec{y}_1;0)=\frac{V_{n,k}(\vec{y}_1;0)}{a_kY_k(0)}\,,\qquad \widehat{V}^{\dagger}_{n,k}(\vec{y}_2;\infty)=\frac{V^{\dagger}_{n,k}(\vec{y}_2;\infty)}{a_kY^*_k(\pi)}\,.
\end{equation}
Comparing \eqref{eq:reducedcondition} with the RHS of \eqref{eq:matchingcondition} then yields the reduced matching condition
\begin{equation}
    z_x^2x^2\mathcal{J}_k(x)=-4\pi^2\,,\qquad k>2\,.
\end{equation}
The antipodal geometry of the classical saddle \eqref{eq:saddle} thus accounts for the factor of $(-1)^k$ in the field theory prediction, while the kinetic and external AdS normalisations reproduce the corresponding coupling dependence and the factor of $(k-1)$, provided $\mathcal{J}_k(x)$ is independent of $k$ and satisfies the reduced matching condition above. Establishing this directly requires an explicit evaluation of the correlator, which should saturate the eight fermionic zero modes. This, together with an independent determination of $z_x$, is left for future work.

\section{Concluding remarks}\label{sect:3}
In this paper, we have studied the non-perturbative corrections to the planar two-point function of two half-BPS operators with conjugate twists obtained via localisation for the quiver theory in Figure \ref{fig:1} using string theory. We first constructed a family of classical Euclidean saddles whose worldsheet localises at a point in AdS$_5$ but wraps the orbifolded great two-sphere $S^2/\mathbb{Z}_L\subset S^5/\mathbb{Z}_L$. Although the external twisted states localise on AdS$_5\times S^1$, the classical worldsheet intersects this locus only at the two marked points, corresponding to the vertex operator insertions. These map to the conical tips of the wrapped two-sphere, which lie at antipodal points of the fixed $S^1$ (cf. Figure \ref{fig:2}). The monodromies imposed by the two conjugate twisted vertex operators fix the fractional part of the winding. The smallest absolute winding gives a classical action $S_{\rm{cl}}=2x\sqrt{\lambda}$, reproducing the exponential suppression obtained from localisation. 

The one-loop spectrum features a single negative mode, accounting for the imaginary nature of the localisation corrections. At generic twist, the product of one-loop determinants over modes of non-zero angular momentum reproduces the non-trivial ratio of twist-dependent Gamma functions in \eqref{eq:stokes} exactly. At half-twist, the one-loop spectrum contains two additional bosonic zero modes relative to the generic twist $(x\neq\frac12)$ case. Treating these in their collective coordinate representation, we correctly reproduce the enhancement by $\sqrt{\lambda}$ of \eqref{eq:L2localisationresult} relative to \eqref{eq:localisationresult}.

Given the string theory construction presented here, the alternating sign factor $(-1)^k$ has a geometric origin. It corresponds to the phase obtained by evaluating the conjugate KK $S^1$ harmonics at the two tips of $S^2/\mathbb{Z}_L$, which lie at antipodal points of the circle fixed by the $\mathbb{Z}_L$ action. For $k>2$, normalising the external AdS$_5$ wavefunctions relative to the perturbative twisted two-point function yields a further factor of $(k-1)$, in agreement with the field theory prediction. Establishing that these two contributions exhaust the $k$-dependence of the amplitude requires evaluating the reduced vertex operator integral over AdS$_5$ position and the eight fermionic collective coordinates explicitly.

In \cite{Beccaria:2023qnu, Korchemsky:2025eyc}, it was shown that the same Fredholm determinants governing the planar two-point functions also enter the first non-planar corrections to the sphere free energy and the half-BPS circular Wilson
loop. As seen from comparing \eqref{eq:localisationresult} to \eqref{eq:npfreenergy} and \eqref{eq:WLnpcorrection}, the structure of the non-perturbative corrections in each case is indeed closely related. This suggests that the same family of saddles constructed in Section \ref{sect:21} may contribute to all three observables at different orders in the genus expansion. 

For the free energy, a possible explanation is provided by the representation of higher-genus string amplitudes in terms of bilocal `handle operators' inserted on a worldsheet of lower genus (see e.g. \cite{Ooguri:1987pk, Skliros:2019bqr} or, more recently, Appendix D in \cite{Tseytlin:2026jcm}). For a given collection of external vertex operators $\mathcal{O}$, the genus-one correction to genus-zero correlator $\braket{O}_0$ is given by the connected part of $\braket{\mathcal{O}\mathcal{H}_1}_0$, that is
\begin{equation}\label{eq:handleop}
\braket{\mathcal{O}}=\braket{\mathcal{O}}_0+\braket{\mathcal{O}\mathcal{H}_1}_0+\dots\,,\qquad     \mathcal{H}_1=g_s^2\sum_{r=0}^{L-1}\int\dd\mathrm{m}\sum_{A,B}\mathcal{V}_{r,A}(u)\mathcal{G}_r^{AB}(\mathrm{q})\mathcal{V}_{L-r,B}(v)\,,
\end{equation}
where $\braket{\dots}_0$ denotes the unnormalised genus-zero string path integral and $\mathcal{H}_1$ is the handle operator. The local measure $\dd\mathrm{m}$ is that associated to the insertion of the $\mathcal{H}_1$ with appropriate gauge fixing understood. It integrates over $u,v$ (the positions of the two ends of the handle) and $\mathrm{q}\equiv e^{i2\pi\tau}$, the modular (`sewing') parameter. The indices $A,B$ label complete sets of intermediate (twisted) string states $\mathcal{V}_{r,A}$, with $\mathcal{G}_r^{AB}(\mathrm{q})$ their effective propagator. A consequence of this construction is that the vertex operators associated with the two ends of the handle necessarily carry conjugate twists.\footnote{Introducing local complex coordinates $z_{u,v}$ centered at the two ends of the handle, the sewing prescription identifies their annular neighborhoods via $z_u z_v=\mathrm{q}$. An anti-clockwise loop around $z_u=0$ thus corresponds to a clockwise loop around $z_v=0$. The holonomies around the two punctures, both defined with respect to anti-clockwise loops, are therefore inverses of one another, namely $\Gamma_L^r$ and $\Gamma_L^{-r}=\Gamma_L^{L-r}$ \cite{Skliros:2019bqr}.} 

Taking $\mathcal{O}=V_{n,k}V^{\dagger}_{n,k}$, the first term in \eqref{eq:handleop} reproduces the sphere amplitude studied in Section \ref{sect:2}, while the second term gives its genus-one correction. Taking instead $\mathcal{O}=\mathbf{1}$, one reproduces the vacuum amplitude in the absence of external insertions, whose torus contribution should then take the schematic form
\begin{equation}\label{eq:H1}
\mathcal {Z}_{\rm string}^{(1)}\sim\braket{\mathcal H_1}_0
=\mathcal{Z}_{\text{untw}}^{(1)}+g_s^2\sum_{n=1}^{L-1}\int\dd\mathrm m\sum_{A,B}
\mathcal G_n^{AB}(\mathrm q)
\braket{\mathcal{V}_{n,A}(u)\mathcal{V}_{L-n,B}(v)}_0\,,
\end{equation}
where we have separated the contribution of untwisted (intermediate) states propagating along the handle. Since the genus-zero path integral carries an overall factor of $g_s^{-2}$, the insertion of the handle operator produces a contribution of order $g_s^0$, as required to reproduce the $\mathcal{O}(N^0)$ correction to the quiver free energy in \eqref{eq:freenergy}. The instantons, however, should only contribute to the non-perturbative part of $F_L^{(0)}$ (i.e. to $\delta_{\rm{np}}F_L^{(0)}$). Thus, even in the absence of external insertions, the genus-one vacuum amplitude involves sphere two-point functions of conjugate twisted vertex operators. These impose precisely the monodromy conditions satisfied by the worldsheet instantons constructed in Section \ref{sect:21}. It is therefore natural to conjecture that these instantons contribute to $\delta_{\rm np}F_L^{(0)}$. Establishing this fact more precisely, as well as a connection of our family of saddles to the disk amplitude, requires, however, further work.

A natural extension of our analysis concerns the non-perturbative corrections to extremal three-point functions involving (un)twisted half-BPS operators. Localisation gives the corresponding planar structure constants entirely in terms of two-point functions (see \cite{Billo:2022lrv,Korchemsky:2025eyc}). An interesting direction would be to understand the origin of this factorisation from the worldsheet perspective. The simplest example is provided by the correlator $\langle T_{n,k}\overline{T}_{L-n,k+k'}U_{k'}\rangle$, where the insertion of an additional untwisted vertex operator $U_{k'}$ leaves the monodromy conditions of the worldsheet unchanged, so that the classical solution constructed in this paper remains, a priori, a candidate saddle.\footnote{More generally, one may consider correlators involving three twisted operators, $\langle T_{n_1,k_1}T_{n_2,k_2}\overline{T}_{L-n_3,k_1+k_2}\rangle$, with $n_1+n_2=n_3\mod L$. In this case, the relevant classical solutions must accommodate three non-trivial monodromies on a sphere with three punctures. It would be interesting to investigate whether such solutions can be constructed from the orbifolded two-sphere $S^2/\mathbb Z_L$, or whether more general embeddings into $S^5/\mathbb Z_L$ are required.}

There are two further regimes of the quiver theory in Figure \ref{fig:1} that merit further study. The first involves the `long quiver' limit of \cite{Korchemsky:2025eyc} where one takes a double-scaling limit so that $L\gg\sqrt{\lambda}\gg 1$. In this case, localisation provides an exact result for the planar twisted two-point function after a resummation of both the perturbative and non-perturbative contributions to \eqref{eq:fredholm}. It is given by a simple ratio of modified Bessel functions, namely
\begin{equation}
    \mathcal{R}_{n,k}\to\frac{4k(k-1)}{\lambda}\frac{\mathrm{I}_k(x\sqrt{\lambda})}{x^2\,\mathrm{I}_{k-2}(x\sqrt{\lambda})}\,.
\end{equation}
It would be very interesting to understand the nature of this double scaling limit from string theory and reproduce this result directly, in particular, understanding the role played by the instantons constructed here. We plan to return to this question in the near future.

The other regime corresponds to deforming the quiver theory away from the equal coupling point. The main motivation for doing this is that one can approach $\mathcal{N}=2$ SQCD in the case where all couplings but one are set to vanish \cite{Gadde:2009dj}. Localisation results at arbitrary couplings are collected in \cite{Zarembo:2020tpf, Ouyang:2020hwd}, as well as in \cite{Bercini:2026sqs}. It would be extremely interesting to explore the behaviour of these observables from a string theory perspective.
\paragraph{Acknowledgements:} I would like to thank Shota Komatsu, Torben Skrzypek, Alessandro Testa and Jesse van Muiden for many helpful discussions. I am especially grateful to Arkady A. Tseytlin for collaboration at earlier stages of the project and for comments on the manuscript. AI was used to aid with the generation of Figure \ref{fig:2} and to check relative signs in some computations. The work of CBM is supported by the STFC DTP research studentship grant ST/Y509231/1.

\appendix
\section{Bosonic fluctuation spectrum}\label{sect:bosonicfluct}
In order to compute the bosonic fluctuation spectrum around the saddle \eqref{eq:saddle}, we first set fluctuations of the coordinates $\phi(\sigma)$ and $\theta(\tau)$ to zero by imposing the static gauge condition. One is then to expand the Nambu-Goto action to quadratic order in the eight physical transverse fluctuations, which we denote by
\begin{equation}
\{\tilde{x}^A, y, v_1,v_2\}\,,\qquad v=v_1+iv_2\,,\qquad A\in\{0,1,\dots,4\}\,,
\end{equation}
and correspond, respectively, to the five real fluctuations along each of the AdS$_5$ directions, the real fluctuation associated to Im$(z_3)$ and the two real fluctuations of the complex $z_2$ coordinate. The quadratic order action reads
\begin{equation}
    S_B^{(2)}=\frac{\sqrt{\lambda}}{4\pi}\int_0^{\pi}\dd\theta\int_0^{2\pi}\dd\sigma\,\sqrt{h}\left[\sum_{A=0}^4\tilde{x}^{A}(-\Delta_h)\tilde{x}^{A}+y(-\Delta_h-2)y+v^*(-\Delta_h-2)v\right]\,,
\end{equation}
where the scalar Laplacian of the induced metric \eqref{eq:inducedmetric} is given by
\begin{equation}\label{eq:scalarLaplacian}
\Delta_h\equiv \frac{1}{\sin\theta}\partial_{\theta}(\sin\theta\,\partial_{\theta})+\frac{1}{x^2\sin^2\theta}\partial_{\sigma}^2\,,\qquad \partial_{\tau}\equiv x\sin\theta\,\partial_{\theta}\,.
\end{equation}
One is to diagonalise the above action by expanding in eigenfunctions of the respective kinetic operators $\mathcal{K}_B$ associated to each fluctuation. The eigenproblem then reads
\begin{equation}
    \mathcal{K}_Bf(\theta,\sigma)=\lambda_B f(\theta,\sigma)\,,\qquad \mathcal{K}_B=-\Delta_h+M_B^2\,,
\end{equation}
for each of the three types of fluctuations. Assuming eigenfunctions of the form $f(\theta,\sigma)=F(\theta)e^{ir\sigma}$, where $r\in\mathbb{R}$, the spectral problem then reduces to
\begin{equation}\label{eq:bosonicspectralprob}
    -F''(\theta)-\cot\theta F'(\theta)+\left(\frac{r^2}{x^2\sin^2\theta}+M_B^2\right)F(\theta)=\lambda_BF(\theta)\,.
\end{equation}
Near the north pole $(\theta\simeq 0)$, \eqref{eq:bosonicspectralprob} becomes, to leading order
\begin{equation}
  F_{\theta\theta}+\frac{1}{\theta}F_{\theta}-\frac{r^2}{x^2\theta^2}F=0\quad\Rightarrow\quad F\sim \theta^{\vert\frac{r}{x}\vert}\,,\;F\sim\theta^{-\vert\frac{r}{x}\vert}\,,
\end{equation}
for $r\neq 0$, and at the south pole one similarly finds that solutions behave like $F\sim(\pi-\theta)^{\vert\frac{r}{x}\vert}$ and $F\sim(\pi-\theta)^{-\vert\frac{r}{x}\vert}$, to leading order. Since $\vert\frac rx\vert\geq 1$ for all fluctuations, it is consistent to keep solutions scaling with positive powers of $\vert\frac rx\vert$, which vanish at the poles, and are thus localised to move within AdS$_5\times S^1$. Introducing $z=\cos\theta$, and factoring out the pole contributions, one finds that $F(z)=(1-z^2)^{\vert\frac{r}{2x}\vert}P(z)$, where $P(z)$ now satisfies the equation
\begin{equation}
(1-z^2)P_{zz}-2\left(1+\left\vert\frac{r}{x}\right\vert\right)zP_z+\left[\lambda_B-M_B^2-\left\vert\frac{r}{x}\right\vert\left(1+\left\vert\frac{r}{x}\right\vert\right)\right]P=0\,.
\end{equation}
Its solutions are given in terms of the Gegenbauer polynomials
\begin{equation}
    P(z)=C_j^{\vert\frac{r}{x}\vert+\frac{1}{2}}(z)\,,\qquad j\in\mathbb{Z}_{\geq 0}\,.
\end{equation}
Up to a choice of normalisation, one thus finds
\begin{equation}
f(\theta,\sigma)=(\sin\theta)^{\frac{\vert r\vert}{x}}C_j^{\vert\frac{r}{x}\vert+\frac{1}{2}}(\cos\theta)e^{ir\sigma}\,,\qquad \lambda_B=\ell(\ell+1)+M_B^2\,,\qquad \ell=j+\frac{\vert r\vert}{x}\,.
\end{equation}
Let us now specialise to the three types of physical fluctuations in the problem. First, note that on the minimal positive branch with $\mu=x>0$, the fluctuations obey, respectively, the following boundary conditions
\begin{equation}\label{eq:bosonicBCs}
    \tilde{x}^A(\theta,\sigma+2\pi)=\tilde{x}^A(\theta,\sigma)\,,\quad y(\theta,\sigma+2\pi)=y(\theta,\sigma)\,,\quad v(\theta,\sigma+2\pi)=e^{-i2\pi x}v(\theta,\sigma)\,,\quad v\equiv v_1+iv_2\,,
\end{equation}
which are inherited from the orbifold action on the original embedding coordinates (cf. \eqref{eq:ZLaction}). For the five AdS$_5$ fluctuations, one finds that
\begin{equation}
    \lambda_B^{(\rm{AdS_5})}=\left(j+\frac{\vert r\vert}{x}\right)\left(j+\frac{\vert r\vert}{x}+1\right)\,,\quad M_B^2=0\,,\quad r\in\mathbb{Z}\,,
\end{equation}
for the $y$ fluctuation, corresponding to Im$(z_3)$
\begin{equation}
\lambda_B^{(y)}=\left(j+\frac{\vert r\vert}{x}\right)\left(j+\frac{\vert r\vert}{x}+1\right)-2\,,\qquad M_B^2=-2\,,\qquad r\in\mathbb{Z}\,,
\end{equation}
and for the complex scalar $v$
\begin{equation}
\lambda_B^{(v)}=\left(j+\left\vert \frac{r}{x}-1\right\vert\right)\left(j+\left\vert \frac{r}{x}-1\right\vert+1\right)-2\,,\qquad M_B^2=-2\,,\qquad r\in\mathbb{Z}\,,
\end{equation}
where, in the latter, we adapted $r\to r-x$ at the level of the ansatz for the eigenfunctions $f$ as per \eqref{eq:bosonicBCs}, and we have chosen the positive minimal branch with $\ell=j+\vert\frac{r}{x}-1\vert$ where $\vert\mu\vert=x$.

Let us now address the zero and negative modes of the bosonic fluctuation spectrum. For the AdS$_5$ fluctuations, one finds five constant zero modes 
\begin{equation}
    -\Delta_h\tilde{x}_0^{A}=0\quad \Rightarrow\quad \tilde{x}^{A}_0=\text{const.}\,,
\end{equation}
corresponding to translations along each of the AdS$_5$ directions. For the $y$ fluctuation, setting $r=0$, one finds the following
\begin{equation}\begin{split}
&j=0\quad \Rightarrow\quad y=1\,,\quad \lambda_B^{(y)}=-2\,,\\
&j=1\quad \Rightarrow\quad y=\cos\theta\,,\quad \lambda_B^{(y)}=0\,,
\end{split}\end{equation}
namely a constant negative mode when $j=0$ and a real zero mode when $j=1$, corresponding to U$(1)$ rotations of $z_3$. Finally, for the complex scalar, choosing the minimal branch together with $r=j=0$ gives two real zero modes as the coefficients of $v\propto \sin\theta e^{-i\mu\sigma}$. Whenever $\mu=x=\frac{1}{2}$, one finds two additional real zero modes at $j=0$ and $r=1$, where $v\propto \sin\theta e^{i\frac{\sigma}{2}}$.
\section{Fermionic fluctuation spectrum}\label{sect:fermionicspectrum}
In order to deal with the fermionic fluctuations, let us first establish some conventions. The quadratic fermionic part of the AdS$_5\times S^5/\mathbb{Z}_{L}$ Green-Schwarz superstring action in conformal gauge is \cite{Metsaev:1998it,Metsaev:2002re, Drukker:2000ep}
\begin{equation}\label{eq:fermionL2}
\tilde{\mathcal{L}}_{F}=i(\eta^{ab}\delta^{IJ}-\varepsilon^{ab}s^{IJ})\overline{\Theta}^{I}\varrho_{a}D_{b}\Theta^{J}\,,
\end{equation}
where
\begin{equation}
\begin{split}\label{eq:fermionicdefs}
&\varrho_{a}=\Gamma_{\hat{A}}e_{a}^{\hat A}\,,\quad e_{a}^{\hat A}=E_{M}^{\hat A}(X)\partial_{a}X^{M}\,,\quad D_{a}\Theta^{I}=(\delta^{IJ}\tilde{D}_{a}-\frac{i}{2}\varepsilon^{IJ}\Gamma_{*}\varrho_{a})\Theta^{J}\,,\\
&\eta^{ab}=\text{diag}(-1,1)\,,\quad s^{IJ}=\mathrm{diag}(1,-1)\,,\quad \varepsilon^{IJ}=\begin{pmatrix}0 & 1 \\-1 & 0\end{pmatrix}\,,\quad \Gamma_{*}=i\Gamma_{01234}\,,\quad\Gamma_{*}^{2}=1\,.
\end{split}
\end{equation}
The indices $I,J=1,2$ label the 10d Majorana-Weyl spinors $\Theta^{I}$, while hatted indices correspond to ten-dimensional frame indices. Here, $\varrho_{a}$ are projections of the 10d Dirac matrices $\Gamma_{\hat A}$ onto the worldsheet, with $X^{M}$ the target space string coordinates corresponding to $\mathrm{AdS}_{5}$ $(M=0,1,2,3,4)$ and $S^{5}/\mathbb{Z}_{L}$ $(M=5,6,7,8,9)$ parts of the metric respectively. The covariant derivative $\widetilde{D}_{a}$ is
\begin{equation}\label{eq:pullbacks}
\widetilde{D}_{a}=\partial_{a}+\frac{1}{4}\omega_{a}^{\hat A\hat B}\Gamma_{\hat A\hat B}\,,\qquad \omega_{a}^{\hat A\hat B}=\partial_{a}X^{M}\omega_{M}^{\hat{A}\hat{B}}\,,
\end{equation}
where $\omega_{a}^{\hat A\hat B}$ denote projections of the 10d Lorentz connection $\omega_{M}^{\hat A\hat B}$ onto the worldsheet. We fix $\kappa$-symmetry by setting $\Theta^{1}=\Theta^{2}\equiv\Theta$, and we may then rewrite the quadratic Lagrangian \eqref{eq:fermionL2} as
\begin{equation}
\label{kfixedfermionicaction}
\widetilde{\mathcal{L}}_{F}=i2\overline{\Theta}\widetilde{D}\,\Theta\,,\qquad \widetilde{D}=\varrho^{a}\widetilde{D}_{a}+\frac{i}{2}\varepsilon^{ab}\varrho_{a}\Gamma_{*}\varrho_{b}\,.
\end{equation}
To obtain the appropriate Euclidean Lagrangian, one needs to Wick rotate the above Lorentzian expression, namely, $\tau\to-i\tau$, which then gives
\begin{equation}
\mathcal{L}_F=-i2\bar{\Theta}D_F\Theta\,,\qquad D_F=\varrho_0\widetilde{D}_0+\varrho_1\widetilde{D}_1+\Gamma_{*}\varrho_0\varrho_1\,,
\end{equation}
where, crucially, the term proportional to $\varepsilon^{ab}$ becomes real relative to the kinetic term. To evaluate the pullbacks of the vielbein and spin connection in \eqref{eq:pullbacks}, it is convenient to introduce coordinates on the covering $S^5$ adapted to the great $S^2$ containing the lift of the classical solution \eqref{eq:embeddedsoln}. Choosing $\psi_0=0$, this two-sphere is defined by $z_2=0$ and $\textrm{Im}(z_3)=0$. We parametrise its three normal directions within $S^5$ by the Cartesian coordinates $(Y,V_1,V_2)$, writing
\begin{equation}
z_1=q\sin\theta e^{i
\phi}\,,\qquad z_2=V_1+iV_2\,,\qquad z_3=q\cos\theta+i Y\,,\qquad q\equiv \sqrt{1-V_1^2-V_2^2-Y^2}\,.
\end{equation}
One then chooses the following `internal' orthonormal frame
\begin{equation}\label{eq:ONframe}
    E^5=q\dd\theta\,,\quad E^6=q\sin\theta\dd\phi\,,\quad E^l=\dd u^l+\frac{u^lu^m\dd u^m}{q(1+q)}\,,\quad u^l=(Y,V_1,V_2)\,,\quad l\in\{7,8,9\}\,.
\end{equation}
On the classical solution \eqref{eq:saddle}, $u^l=0$. Assuming the minimal positive winding branch $\mu=x>0$, one may compute
\begin{equation}
  \omega_0^{\hat{A}\hat{B}}=0\,,\qquad \omega_1^{56}=-x\cos\theta\,,\qquad  \varrho_0=x\sin\theta\,\Gamma_5\,,\qquad \varrho_1=x\sin\theta\,\Gamma_6\,,\qquad \{\varrho_0,\varrho_1\}=0\,.
\end{equation}
One then obtains the following chiral map
\begin{equation}\label{eq:reducedspectralproblem}
\mathcal{D}_F\equiv\frac{D_F}{x^2\sin^2\theta}=\Gamma_5\left(\partial_{\theta}+\frac{\cot\theta}{2}\right)+\frac{\Gamma_6}{x\sin\theta}\partial_\sigma+\Gamma_{*}\Gamma_{56}\,.
\end{equation}
Recall that the fermion $\Theta$ in \eqref{eq:fermionL2} is a ten-dimensional Majorana-Weyl spinor with 16 real components. Every term in $\mathcal{D}_F$ contains an odd number of $\Gamma$ matrices, so it maps positive chirality ten-dimensional spinors to negative chirality spinors. A convenient representation for the ten-dimensional gamma matrices is\footnote{The explicit forms of the five-dimensional matrices on AdS$_5$ are
\begin{equation}
\gamma_0^{\rm{AdS}}=i\rho_3\otimes\rho_3\,,\;\;\gamma_1^{\rm{AdS}}=\rho_1\otimes\mathbf{1}_2\,,\;\;\gamma_2^{\rm{AdS}}=\rho_2\otimes\mathbf{1}_2\,,\;\;\gamma_3^{\rm{AdS}}=\rho_3\otimes\rho_1\,,\;\;\gamma_4^{\rm{AdS}}=\rho_3\otimes\rho_2\,,\;\;\{\gamma_A,\gamma_B\}=2\eta_{AB}\mathbf{1}_4\,,
\end{equation}
while on the sphere they are
\begin{equation}
\gamma_5=\sigma_1\otimes\mathbf{1}_2\,,\;\gamma_6=\sigma_2\otimes\mathbf{1}_2\,,\;\gamma_7=-\sigma_3\otimes\widetilde{\sigma}_3\,,\;\gamma_8= \sigma_3\otimes\widetilde{\sigma}_1\,,\;\gamma_9=\sigma_3\otimes\widetilde{\sigma}_2\,,\quad \{\gamma_{A'},\gamma_{B'}\}=2\delta_{A'B'}\mathbf{1}_4\,.
\end{equation}}
\begin{equation}
    \Gamma_{A}=\gamma_A^{\rm{AdS}}\otimes\mathbf{1}_4\otimes\tau_1\,,\quad \Gamma_{A'}=\mathbf{1}_4\otimes\gamma_{A'}\otimes\tau_2\,,\quad \Gamma_{*}=\mathbf{1}_4\otimes\mathbf{1}_4\otimes\tau_1\,,\quad A\in\{0,1,\dots 4\}\,,\quad A'\in\{5,6,\dots,9\}\,,
\end{equation}
where $\rho_i$, $\sigma_i$, $\widetilde{\sigma}_i$ and $\tau_i$ denote standard two-dimensional Pauli matrices acting on the AdS$_5$, two-component Dirac index, normal-spin and chirality factors of the 10d spinor space factorisation, respectively.\footnote{We are factorising the 10d spinor space as $\mathbb{C}^{32}=\mathbb{C}^4_{\rm{AdS}}\otimes \mathbb{C}^2\otimes\mathbb{C}^2\otimes\mathbb{C}^2_{\pm}$, where $\mathbb{C}^4$ is associated to the AdS$_5$ spinor index subspace, the first and second $\mathbb{C}^2$ factors correspond to, respectively, the worldsheet Dirac components mixed by the kinetic operator and the normal-plane spin determining the orbifold charge, while the last $\mathbb{C}^2$ carries the ten-dimensional chirality eigenspaces.} The relevant quantities become
\begin{equation}\label{eq:somegammas}
\Gamma_{*}=\mathbf{1}_4\otimes\mathbf{1}_4\otimes\tau_1\,,\quad \Gamma_{11}=\mathbf{1}_4\otimes\mathbf{1}_4\otimes\tau_3\,,\quad \Gamma_{56}=\mathbf{1}_4\otimes (i\sigma_3\otimes\mathbf{1}_2)\otimes\mathbf{1}_2\,,\quad \Gamma_{89}=\mathbf{1}_4\otimes(\mathbf{1}_2\otimes i\widetilde{\sigma}_3)\otimes\mathbf{1}_2\,.
\end{equation}
Writing $\ket{\pm}$ for the $\tau_3$ eigenstates and choosing the normal-spin
basis so that $\widetilde\sigma_3\ket{s}=-s\ket{s}$, $s=\pm1$, a complexified positive chirality spinor $\Psi_{+}$ may be decomposed as
\begin{equation}\label{eq:positivespinor}
    \Psi_{+}=\sum_{\alpha=1}^4\sum_{s=\pm 1}\sum_{\kappa=1}^2\psi_{\alpha s \kappa }\,e_\alpha\otimes u_\kappa\otimes\ket s\otimes\ket +\,,
\end{equation}
where $\alpha\in\{1,2,3,4\}$ is an AdS$_5$ spinor index, $\kappa$ labels the two components of $\psi_{\alpha s}=(\psi_{\alpha s1},\psi_{\alpha s2})^{\mathsf T}$ and $s$ labels the eigenvalue $\Gamma_{89}\ket{s}=-is\ket{s}$. Using the fact that $\tau_1\ket{\pm}=\ket \mp\,,\; \tau_2\ket\pm=\pm i\ket \mp\,,\;\tau_3\ket{\pm}=\pm\ket{\pm}$, one can then write
\begin{equation}
\mathcal D_F\Psi_+=\sum_{\alpha,s,\kappa}\bigl(\widetilde{\mathcal D}_F\psi_{\alpha s}\bigr)_\kappa e_\alpha\otimes u_\kappa\otimes \ket s\otimes\ket -\,,\end{equation}
where $\widetilde{D}_F$ is the reduced Dirac operator
\begin{equation}\label{eq:2dfermionicKO}
\widetilde{\mathcal D}_F= i\sigma_1\left(\partial_\theta+\frac{\cot\theta}{2}\right)+\frac{i\sigma_2}{x\sin\theta}\partial_\sigma+i\sigma_3\,,
\end{equation}
acting on the two-dimensional spinor component $\psi_{\alpha s}$, labelled by the index pair $(\alpha,s)$. Identifying the chiral component bases ($\ket\pm)$ after acting with $\mathcal{D}_F$, the reduced spectral problem becomes
\begin{equation}
\widetilde{\mathcal D}_F\psi_{\alpha s}(\theta,\sigma)
=\lambda_F\,\psi_{\alpha s}(\theta,\sigma)\,,
\end{equation}
with the Majorana condition pairing the $s=\pm1$ sectors, thus leaving four independent complex two-component spinors (i.e. a total of 16 real components). The boundary conditions
\begin{equation}\label{eq:fermionbcs}
    \psi_{\alpha s}(\theta,\sigma+2\pi)=e^{-is\pi x}\psi_{\alpha s}(\theta,\sigma)\,,
\end{equation}
then imply a decomposition of the eigenfunctions of the form
\begin{equation}\label{eq:eigenfunction}
\psi_{\alpha s}(\theta,\sigma)=\sum_{r\in\mathbb{Z}}e^{i\left(r-\frac{sx}{2}\right)\sigma}\begin{pmatrix}f(\theta)\\
g(\theta)\end{pmatrix}\,.
\end{equation}
To understand the origin of the boundary condition on $\psi_{\alpha s}$, we lift the orbifold action \eqref{eq:ZLaction} to the spin bundle. On the minimal positive branch, this action rotates the $z_{1,2}$ complex target space planes by $\pm2\pi x$, respectively. Denoting the corresponding commuting Clifford spin generators by $\mathcal{J}_{1,2}$ (where $\mathcal{J}_1^2=\mathcal{J}_2^2=-1$), the lift of the $\mathbb{Z}_L$ action to the spin bundle implies that
\begin{equation}
    \chi(\tau,\sigma+2\pi)=e^{\pi x(\mathcal{J}_1-\mathcal{J}_2)}\chi(\tau,\sigma)\,,
\end{equation}
where $\chi$ denotes a Green-Schwarz fermion evaluated along a lift of the classical embedding to the covering AdS$_5\times S^5$ target space. In terms of the adapted frame $(\theta,\sigma)$ of the Dirac operator above, we have
\begin{equation}
    \chi=S(\theta,\sigma)\widetilde{\chi}\,,\qquad S(\theta,\sigma)=e^{\frac{\phi\mathcal{J}_1}{2}}S(\theta)\,,\qquad \phi(\sigma)=x\sigma+\phi_0\,,
\end{equation}
where $\widetilde{\chi}$ denotes the fermion in the adapted frame and $S(\theta,\sigma)$ is a rotation aligning the frame along the polar angle $\theta$. This rotation leaves the complex $z_2$ plane unchanged, whose orthonormal directions are labelled by $(8,9)$ in the adapted frame (cf. \eqref{eq:ONframe}). Consequently,
\begin{equation}
    S(\theta,\sigma+2\pi)=e^{\pi x\mathcal{J}_1}S(\theta,\sigma)\,,\qquad S^{-1}\mathcal{J}_2 S=-\Gamma_{89}\,.
\end{equation}
One thus finds that the transition function for the adapted spinor is
\begin{equation}
    \widetilde{\chi}(\theta,\sigma+2\pi)=S(\theta,\sigma+2\pi)^{-1}e^{\pi x(\mathcal{J}_1-\mathcal{J}_2)}S(\theta,\sigma)\widetilde{\chi}(\theta,\sigma)=e^{\pi x\Gamma_{89}}\widetilde{\chi}(\theta,\sigma)\,.
\end{equation}
Resolving the spin eigenvalues $\Gamma_{89}\widetilde{\chi}=-is\widetilde{\chi}$ where $s=\pm 1$ then gives the boundary conditions \eqref{eq:fermionbcs}.

Acting with the reduced Dirac operator, one then finds
\begin{equation}\label{eq:fermiongfrelation}
    g(\theta)=\frac{i}{\lambda_F+i}\left[\partial_{\theta}+\frac{\cot\theta}{2}-\left(\frac rx-\frac s2\right)\csc\theta\right]f(\theta)\,,
\end{equation}
where $f(\theta)$ satisfies
\begin{equation}
    -f''(\theta)-\cot\theta f'(\theta)+\left[\frac{(\tfrac rx-\tfrac s2)^2-(\frac{r}{x}-\frac{s}{2})\cos\theta+\frac 14}{\sin^2\theta}+\frac{1}{4}\right]f(\theta)=(\lambda_F^2+1)f(\theta)\,.
\end{equation}
Near the pole at $\theta\simeq 0$, one has $f\sim \theta^{\pm\vert\frac{r}{x}-\frac{s}{2}-\frac 12\vert}$ and $g\sim \theta^{\pm\vert\frac{r}{x}-\frac{s}{2}+\frac 12\vert}$ while near $\theta\simeq\pi$ one finds $f\sim (\pi-\theta)^{\pm\vert\frac{r}{x}-\frac{s}{2}+\frac 12\vert}$ and $g\sim (\pi-\theta)^{\pm\vert\frac{r}{x}-\frac{s}{2}-\frac 12\vert}$. As before, choosing the regular spinor domain selects solutions with non-negative exponents near the poles. If one defines $z=\cos\theta$, then
\begin{equation}
f(z)=(1-z)^{\frac{\alpha}{2}}(1+z)^{\frac{\beta}2}P(z)\,,\qquad \alpha\equiv \left\vert\frac{r}{x}-\frac{s}{2}-\frac 12\right\vert\,,\quad \beta\equiv \left\vert\frac{r}{x}-\frac{s}{2}+\frac 12\right\vert\,,\quad r\in\mathbb{Z}\,,\quad s=\pm 1\,,
\end{equation}
and the radial equation becomes the Jacobi equation
\begin{equation}
(1-z^2)P''(z)+\left[\beta-\alpha-(\alpha+\beta+2)z\right]P'(z)+\left[\lambda_F^2+1-\frac{(\alpha+\beta+1)^2}{4}\right]P(z)=0\,,
\end{equation}
whose solutions are the Jacobi polynomials
\begin{equation}
    P(z)=P_j^{(\alpha,\beta)}(z)\,,\qquad j\in\mathbb{Z}_{\geq 0}\,,\qquad \lambda_F^2=\left(j+\frac{\alpha+\beta+1}{2}\right)^2-1\,.
\end{equation}
Reinstating the original notation, the fermionic eigenvalues are
\begin{equation}
    \lambda_F^{\pm,s}=\pm\sqrt{\left(j+\left\vert\frac rx-\frac s 2\right\vert+\frac12\right)^2-1}\,,\quad j\in\mathbb{Z}_{\geq 0}\,,\quad r\in\mathbb{Z}\,,\quad s=\pm 1\,,\quad x=\min\left(\frac nL,1-\frac nL\right)\,.
\end{equation}
Fermionic zero modes occur whenever $\lambda_F=0$, which is achieved only when $j=r=0$. This condition then determines the (unit normalised) zero mode eigenfunction profiles (cf. \eqref{eq:eigenfunction}) to be
\begin{equation}\label{eq:fermion0modes}
\psi_{\alpha +}^{(0)}=\frac{e^{-i\frac{x\sigma}{2}}}{\sqrt{4\pi x}}\begin{pmatrix}
\sin\frac\theta 2\\
\cos\frac \theta 2
\end{pmatrix}\,,\qquad \psi_{\alpha -}^{(0)}= \frac{e^{i\frac{x\sigma}{2}}}{\sqrt{4\pi x}}\begin{pmatrix}
\cos\frac\theta 2\\
-\sin\frac \theta 2
\end{pmatrix}\,.
\end{equation}
There is only one independent profile for each of the eight $(\alpha, s)$ pairs.

The zero-mode sector $(j=r=0)$ requires special treatment because \eqref{eq:2dfermionicKO} is not diagonalisable there. For each pair $(\alpha,s)$, the normalised zero-mode profile $\psi_{\alpha s}^{(0)}$ and its `orthogonal' partner $\sigma_3\psi_{\alpha s}^{(0)}$ satisfy
\begin{equation}
\widetilde{\mathcal D}_F\psi_{\alpha s}^{(0)}=0\,,\qquad \widetilde{\mathcal D}_F \bigl(\sigma_3\psi_{\alpha s}^{(0)}\bigr)=2i\psi_{\alpha s}^{(0)}\,.
\end{equation}
Thus, in this orthonormal basis, the restricted operator and its `squared' value are
\begin{equation}
\widetilde{\mathcal D}_F\bigg\vert_{\alpha,s} =\begin{pmatrix} 0&2i\\0&0\end{pmatrix}\,, \qquad \widetilde{\mathcal D}_F^\dagger\widetilde{\mathcal D}_F\bigg\vert_{\alpha,s}=\begin{pmatrix}0&0\\0&4\end{pmatrix}\,.
\end{equation}
Although both eigenvalues vanish, this non-diagonalisable block has only one independent eigenvector. Its kernel is spanned by the zero mode profile, while the orthogonal partner is mapped to $2i$ times that profile. The two singular values are therefore $0$ and $2$. To remove only genuine zero modes, we define the magnitude of the primed determinant by
\begin{equation}\label{eq:fermiondetprescription}
\bigl|\text{det}'\widetilde{\mathcal D}_F\bigr| \equiv\sqrt{ \text{det}'\left(\widetilde{\mathcal D}_F^\dagger\widetilde{\mathcal D}_F\right)}\,.
\end{equation}
Each two (complex) dimensional $(\alpha,s)$ block consequently contributes a factor of $2$ to this determinant magnitude. There are eight such blocks on the complexified positive-chirality spinor space, corresponding to all possible combinations of $(\alpha, s)$. These all contribute a factor of
\begin{equation}
\left\vert\text{det}'\widetilde{\mathcal D}_F\right\vert^{1/2}_{j=r=0}=\left[\text{det}'\left(\widetilde{\mathcal D}_F^\dagger\widetilde{\mathcal D}_F\right)\right]^{1/4}_{j=r=0}=(4^8)^{1/4} =2^4\,,
\end{equation}
which is precisely the factor appearing in \eqref{eq:divergentpart}. The genuine fermionic zero modes are excluded from the determinant and must be treated separately via the corresponding integrals over their collective coordinates.

\section{Collective coordinate measures and normalisation}\label{sect:collective}
The classical solution \eqref{eq:embeddedsoln} is not an isolated saddle point of the string path integral, but rather belongs to a continuous family of (unstable) saddles with the same area and monodromies. The parameters labelling this family are known as (bosonic) collective coordinates. Infinitesimal variations of these coordinates induce normal displacements of the worldsheet corresponding to bosonic zero modes, which, at generic twist, are generated by target-space isometries broken by the saddle. Similarly, the fermionic zero modes are parametrised by a set of Grassmann-valued collective coordinates. Neither set of zero-mode coefficients appears in the quadratic action, and so the Gaussian approximation thus leaves the bosonic integrals unsuppressed, while the fermionic integrals vanish unless the zero modes are saturated. The general prescription to treat them is to indeed exclude them from the fluctuation determinant and trade their integration variables for an integral over the set of appropriate collective coordinates (see e.g. \cite{Medina-Rincon:2018wjs}).\footnote{In \cite{Gautason:2023igo}, an alternative treatment of the zero modes was performed, consisting of finding a suitable deformation of the background that lifts the zero modes, and then take the limit where the deformation parameter becomes zero again.} In this appendix, we compute the explicit collective coordinate measures arising from this exchange of integration variables both for generic $0<x<\frac 12$ and for the special case of $x=\frac 12$.

Let us first make some remarks on the normalisation of the path integral measures. The quadratic fluctuation actions obtained in the previous appendices may be rewritten compactly as
\begin{equation}\label{eq:quadS}
S_{B}^{(2)}+S_F^{(2)}=\frac{T}{2}\left[\langle\tilde{X}_a,\mathcal{K}_{ab}\tilde{X}_b\rangle-4i\langle\bar\Theta,\mathcal{D}_{F}\Theta\rangle\right]\,,
\end{equation}
where $a,b$ label the eight bosonic directions in an orthonormal
frame normal to the worldsheet, and the brackets are defined as
\begin{equation}\label{eq:innerproducts}
\langle\tilde X_a,\mathcal K_{ab}\tilde X_b\rangle=x\int\dd\theta\,\dd\sigma\,\sin\theta\,\tilde X_a\,\mathcal K_{ab}\tilde X_b\,,\qquad \langle\bar \Theta,\mathcal D_{F} \Theta\rangle=x\int\dd\theta\,\dd\sigma\,\sin\theta\,\bar{\Theta}\,\mathcal D_{F}\Theta\,.
\end{equation}
In the above, $\tilde{X}$ and $\Theta$ collectively denote the eight physical bosonic and fermionic modes of the string, while $\mathcal{K}_{ab}$ and $\mathcal{D}_{F}$ refer to the bosonic and fermionic kinetic operators. We choose orthonormal bases for the fluctuation modes such that
\begin{equation}\label{eq:ONbases}
\tilde{X}=\sum_ne_n^B a^n\,,\qquad 2\Theta=\sum_n e_n^Fb^n\,,\qquad \langle e_n^B,e_{n'}^B\rangle=\delta_{n n'}=\langle  e_n^F, e_{n'}^F \rangle\,,
\end{equation}
where $ a^n\in\mathbb{R}$ and $b^n$ are Grassmann. Note that expanding $2\Theta$ instead of $\Theta$ absorbs the factor of $4$ in the fermionic term of \eqref{eq:quadS}, leaving the common overall normalisation $\frac T2$. We take the Gaussian measures to be
\begin{equation}\begin{split}
&[\mathcal{D}\tilde{X}]=\prod_n\sqrt{\frac{T}{2\pi}}\dd a^n\implies \sqrt{\frac{T}{2\pi}}\int_{\mathbb{R}} \dd a\,e^{-\frac{T}{2}\lambda_B a^2}=\lambda_B^{-1/2}\,,\qquad \lambda_B> 0\,,\\
&[\mathcal{D}\Theta]=\prod_n\,T^{-1/2}\dd b^n\implies \frac{1}{T}\int \dd b^1\dd b^2\,e^{T b^2b^1}=\mathbf{1}\,.
\end{split}\end{equation}
With these conventions, \eqref{eq:schematicA2} then produces the appropriate factor of $(\text{Sdet}'\mathbb{K})^{-1/2}$. 

Let us now focus on the zero mode subspace of these fluctuations, which may be parametrised in their respective `collective coordinate' bases. In this basis, the bosonic zero modes are described as the normal displacement generated by an infinitesimal change of the collective coordinates $\xi^i$, so that\footnote{A priori, $\frac{\partial X_{\rm cl}}{\partial\xi^i}=f_i^B+\varepsilon^a_i\,\partial_aX_{\rm cl}$
may also contain a component tangential to the worldsheet. This component corresponds to a worldsheet reparametrisation, which changes the parametrisation of the saddle surface, and is removed by the gauge fixing.}
\begin{equation}
    \widetilde{X}_0=\sum_{i=1}^{N_B} f_i^B\,\delta\xi^i\,,\qquad f_i^B(\xi)=\left(\frac{\partial X_{\rm{cl}}}{\partial\xi^i}\right)^{\perp}\,,
\end{equation}
while for the fermionic zero modes we write 
\begin{equation}
    2\Theta_0=\sum_{p=1}^{N_F}f_p^F\eta^p\,,\qquad \mathcal{D}_F f_p^F=0\,,
\end{equation}
where $f_p^F$ carry all spinor indices (see e.g. \eqref{eq:positivespinor}) such that their two-component part satisfies $\widetilde{\mathcal{D}}_F\psi_{\alpha,s}^{(0)}=0$, with $\widetilde{\mathcal{D}}_{F}$ the fermionic kinetic operator in \eqref{eq:2dfermionicKO}, in each $(\alpha,s)$ sector. The labels $N_B$ and $N_F$ refer to the number of bosonic and fermionic zero modes, respectively. The above definition does not fix the normalisations of the profiles $f_p^F$, whose choice we will specify later. The `collective coordinate' bases are related to the orthonormal bases \eqref{eq:ONbases} via the change of basis matrices
\begin{equation}f_i^B=\sum_{n=1}^{N_B}e_n^B(\mathcal{M}_B)_{ni},\quad a^n=\sum_{i=1}^{N_B} (\mathcal{M}_B)^n_{i}\,\delta\xi^i\,,\qquad f_p^F=\sum_{n=1}^{N_F}e_n^F(\mathcal{M}_F)_{np}\,,\quad b^n=\sum_{p=1}^{N_F}(\mathcal{M}_F)_{np}\eta^p\,,
\end{equation}
in the respective zero mode subspaces. The full collective coordinate measures are then defined by \cite{Medina-Rincon:2018wjs}
\begin{equation}\begin{split}\label{eq:CCmeasures}
& \dd\mu_B=\left(\frac{T}{2\pi}\right)^{\frac{N_B}{2}}\left\vert\det \mathcal{M}_B\right\vert\dd^{N_B}\xi=\left(\frac{T}{2\pi}\right)^{\frac{N_B}{2}}\sqrt{\det\mathcal{G}_B}\,\dd^{N_B}\xi\,,\\
&\dd\mu_F=T^{-\frac{N_F}{2}}(\det\mathcal{M}_F)^{-1}\dd^{N_F}\eta=T^{-\frac{N_F}{2}}(\det\mathcal{G}_F)^{-1/2}\,\dd^{N_F}\eta\,,
\end{split}\end{equation}
where the matrices $\mathcal{G}_{B}$ and $\mathcal{G}_{F}$ measure the overlaps of the collective coordinate zero modes using the inner products in \eqref{eq:innerproducts}. Given the above relations, these matrices are defined as
\begin{equation}\begin{split}\label{eq:grammatrices}
&(\mathcal{G}_B)_{ij}=(\mathcal{M}^{\mathsf{T}}_B\mathcal{M}_B)_{ij}=x\int\dd\theta\dd\sigma\,\sin\theta\,G_{MN}(X_{\rm{cl}})(f_i^B)^M(f_j^B)^N\,,\\
&(\mathcal{G}_F)_{pq}=(\mathcal{M}_F^{\dagger}\mathcal{M}_F)_{pq}=x\int\dd\theta\dd\sigma\,\sin\theta\,(f_p^F)^{\dagger}f_q^F\,.
\end{split}\end{equation}
For the bosonic case, $G_{MN}(X_{\rm{cl}})$ contracts the two normal displacement vectors, while for fermions, $(f_p^F)^{\dagger}f_q^F$ gives the real inner product of the Majorana spinor zero mode profiles up to a choice of normalisation.

Let us now consider the classical solution \eqref{eq:saddle}. We first fix $\tau_0=\phi_0=0$ by residual worldsheet reparametrisations. The solution \eqref{eq:saddle} belongs to the family of saddles described by
\begin{equation}\label{eq:saddlefam}
    z_1=\frac{\sin\theta(\tau) e^{ix\sigma}}{\sqrt{1+\vert c\vert^2}}\,,\quad  z_2=\frac{c\,\sin\theta(\tau) e^{-ix\sigma}}{\sqrt{1+ \vert c\vert^2}}\,,\quad z_3=e^{i\psi_0}\cos\theta(\tau)\,,\quad x_{\rm{AdS}}^A=x_0^A\,,
\end{equation}
with $\theta(\tau)$ as in \eqref{eq:thetasoln}. This family is parametrised by the set of eight (bosonic) collective coordinates
\begin{equation}
    \xi^i=\{x_0^A\,,\psi_0\,,c_1\,,c_2\}\,,\qquad c\equiv c_1+ic_2\,,\qquad A\in\{0,\dots, 4\}\,.
\end{equation}
Geometrically, $x_0^A$ specify the position of the point-like saddle on AdS$_5$, while $\psi_0$ corresponds to the freedom to rotate the antipodal points of the classical solution along the fixed $S^1\subset S^5/\mathbb{Z}_L$, and $c_{1,2}$ parametrise the $\mathbb{CP}^1$ of saddle orientations generated by SU$(2)_R$ rotations of $(z_1,\bar{z}_2)$. One can explicitly check that the above family of saddles has the induced metric of \eqref{eq:inducedmetric}, and hence the same area term $\mathrm{A}(x)=2x\sqrt{\lambda}$. 

Using the measure definitions in \eqref{eq:CCmeasures} together with \eqref{eq:grammatrices}, for $0<x<\frac 12$, the relevant (bosonic) matrix elements are
\begin{equation}\begin{split}
(\mathcal{G}_B)_{AB}=2\pi x\int_0^{\pi}\dd\theta\,\sin\theta \,g_{AB}^{\rm{AdS}}(x_0)=4\pi x\,g^{\rm{AdS}}_{AB}(x_0)\,,\quad (\mathcal{G}_B)_{\psi_0\psi_0}=2\pi x\int_0^\pi\dd\theta\,\sin\theta\cos^2\theta=\frac{4\pi x}{3}\,,
\end{split}\end{equation}
where we used the fact that in the orthonormal frame \eqref{eq:ONbases} at the constant values $x_0^A$, the AdS metric becomes $\delta_{AB}$, and that $G_{MN}(X_{\rm{cl}})f_{\psi_0}^Mf_{\psi_0}^N=\vert\partial_{\psi_0}z_3\vert^2=\cos^2\theta$, which supplies the additional trigonometric factor in the integral. For the $c_{1,2}$ entries of $\mathcal{G}_B$, $\partial_{c_i}X_{\rm{cl}}$ has a component along $\partial_{\sigma}X_{\rm{cl}}$, which must be projected out. The normal components then read
\begin{equation}
G_{MN}(\partial_{c_{i}}X_{\rm{cl}})^{\perp, M}(\partial_{c_j}X_{\rm{cl}})^{\perp, N}=\frac{\sin^2\theta}{(1+\vert c\vert^2)^2}\delta_{ij}\,,
\end{equation}
so that
\begin{equation}
(\mathcal{G}_B)_{c_{1,2}}=2\pi x\int_0^\pi\dd\theta\,\sin^3\theta\,\frac{\mathbf{1}_2}{(1+\vert c\vert^2)^2}=\frac{8\pi x}{3}\frac{\mathbf{1}_2}{(1+\vert c\vert^2)^2}\,.
\end{equation}
Combining all the elements the full matrix becomes
\begin{equation}
   \mathcal{G}_{B}=4\pi x\,\text{diag}\left(\mathbf{1}_5,\frac13,\frac{2\,\mathbf{1}_2}{3(1+\vert c\vert^2)^2}\right)\,,
\end{equation}
so that using the definition in \eqref{eq:CCmeasures} with $N_B=8$, the invariant (bosonic) volume element in the space of saddles reads
\begin{equation}
\dd\mu_B=\frac{2}{3\sqrt{3}}\left(\frac{\mathrm{A}(x)}{2\pi}\right)^4\dd\mathrm{vol}_{\rm{AdS}_5}(x_0^A)\dd\psi_0\dd^2\Omega\,,\qquad \dd^2\Omega\equiv \frac{\dd c_1\dd c_2}{(1+\vert c\vert^2)^2}\,,\quad \int_{\mathbb{CP}^1}\dd^2\Omega=\pi\,,
\end{equation}
where we have absorbed the $c$-dependent factor of $(\mathcal{G}_B)_{c_{1,2}}$ into the measure $\dd^2\Omega$, which gives the Fubini-Study area element on $\mathbb{CP}^1$. At the special point of $x=\frac 12$, both $(z_1,z_2)$ obey the same antiperiodic boundary condition (cf. \eqref{eq:orbifoldBCs}), so that the additional SU$(2)_L$ rotations mixing these two planes preserve the correct monodromy. The presence of the two additional bosonic zero modes $c_{3,4}$ enlarges the orientation space of the saddle into $\mathbb{CP}^1\times\widetilde{\mathbb{CP}}^1$, contributing an additional multiplicative factor to the volume element such that
\begin{equation}\label{eq:12measure}
\dd\mu_B^{x=\frac 12}=\frac{4}{9\sqrt{3}}\left(\frac{\mathrm{A}(\tfrac12)}{2\pi}\right)^5\dd\mathrm{vol}_{\rm{AdS}_5}(x_0^A)\dd\psi_0\dd^2\Omega\dd^2\widetilde{\Omega}\,,\qquad \dd^2\widetilde{\Omega}\equiv \frac{\dd c_3\dd c_4}{(1+c_3^2+c_4^2)^2}\,,\quad \int_{\widetilde{\mathbb{CP}}^1}\dd^2\widetilde{\Omega}=\pi\,.
\end{equation}
In terms of the zero mode profiles $\psi_{\alpha,s}^{(0)}$ in \eqref{eq:fermion0modes}, one finds that
\begin{equation}\begin{split}\label{eq:fermionrelation}
&e_{2\alpha-1}^F=\frac{1}{\sqrt{2}}\sum_{s=\pm 1}e_\alpha\otimes\psi_{\alpha,s}^{(0)}\otimes \ket{s}\otimes\ket{+}\,,\quad e_{2\alpha}^F=\frac{1}{i\sqrt{2}}\sum_{s=\pm 1}se_\alpha\otimes\psi_{\alpha, s}^{(0)}\otimes\ket{s}\otimes\ket{+}\,,\qquad \alpha\in\{1,2,3,4\}\,,
\end{split}\end{equation}
for the fermionic orthonormal frame in \eqref{eq:ONbases}. We fix the scale of the Grassmann collective coordinates by choosing profiles of unit pointwise norm in the expansion of $2\Theta_0$. It then follows that
\begin{equation}
    (e_p^F)^{\dagger}e_q^F=\frac{\delta_{pq}}{4\pi x}\,,\qquad f_p^F=\sqrt{4\pi x}\,e_p^F\,\implies \mathcal{M}_F=\sqrt{4\pi x}\,\mathbf{1}_8\,,
\end{equation}
as well as
\begin{equation}
    \Theta_0=\sqrt{\pi x}\sum_{p=1}^8e_p^F\eta^p\,.
\end{equation}
Since the fermionic fluctuations do not develop additional zero modes at $x=\frac 12$, $N_F=8$ for all values of the twist $x$, and they may be treated on the same footing. Using the definition of the fermionic measure \eqref{eq:CCmeasures}, together with the explicit profiles defined in \eqref{eq:fermionrelation} (cf. \eqref{eq:fermion0modes}) the appropriate matrix components read
\begin{equation}
    (\mathcal{G}_F)_{pq}= 2\pi x\int_0^\pi\dd\theta\,\sin\theta\,(f_p^F)^{\dagger}f_q^F=4\pi x\,\delta_{pq}\,\implies \dd\mu_F= \mathrm{A}(x)^{-4}\,\dd^8\eta\,.
\end{equation}

\bibliographystyle{JHEP}
\bibliography{sample}

@article{Beccaria:2022ypy,
    author = "Beccaria, M. and Korchemsky, G. P. and Tseytlin, A. A.",
    title = "{Strong coupling expansion in {\ensuremath{\mathscr{N}}} = 2 superconformal theories and the Bessel kernel}",
    eprint = "2207.11475",
    archivePrefix = "arXiv",
    primaryClass = "hep-th",
    reportNumber = "IPhT--T22/040, Imperial-TP-AT-2022-04",
    doi = "10.1007/JHEP09(2022)226",
    journal = "JHEP",
    volume = "09",
    pages = "226",
    year = "2022"
}

@article{Korchemsky:2025eyc,
    author = "Korchemsky, Gregory P. and Testa, Alessandro",
    title = "{Correlation functions in four-dimensional superconformal long circular quivers}",
    eprint = "2501.17223",
    archivePrefix = "arXiv",
    primaryClass = "hep-th",
    doi = "10.1007/JHEP07(2025)223",
    journal = "JHEP",
    volume = "07",
    pages = "223",
    year = "2025"
}

@article{Skrzypek:2023fkr,
    author = "Skrzypek, Torben and Tseytlin, Arkady A.",
    title = "{On AdS/CFT duality in the twisted sector of string theory on AdS$_{5}${\texttimes} S$^{5}$/{\ensuremath{\mathbb{Z}}}$_{2}$ orbifold background}",
    eprint = "2312.13850",
    archivePrefix = "arXiv",
    primaryClass = "hep-th",
    reportNumber = "Imperial-TP-AT-2023-07",
    doi = "10.1007/JHEP03(2024)045",
    journal = "JHEP",
    volume = "03",
    pages = "045",
    year = "2024"
}

@article{Martinez:2025jjq,
    author = "Barredo Mart{\'\i}nez, Carlos and Skrzypek, Torben",
    title = "{Exploring the twisted sector of {\ensuremath{\mathbb{Z}}}$_{L}$ orbifolds: matching {\ensuremath{\alpha}}'-corrections to localisation}",
    eprint = "2512.16984",
    archivePrefix = "arXiv",
    primaryClass = "hep-th",
    reportNumber = "Imperial-TP-2025-CBM-01, DESY-25-190",
    doi = "10.1007/JHEP05(2026)157",
    journal = "JHEP",
    volume = "05",
    pages = "157",
    year = "2026"
}

@article{Beccaria:2023qnu,
    author = "Beccaria, M. and Korchemsky, G. P.",
    title = "{Four-dimensional $\mathcal{N}$ = 2 superconformal long circular quivers}",
    eprint = "2312.03836",
    archivePrefix = "arXiv",
    primaryClass = "hep-th",
    reportNumber = "IPhT-T23/113",
    doi = "10.1007/JHEP04(2024)054",
    journal = "JHEP",
    volume = "04",
    pages = "054",
    year = "2024"
}

@article{Billo:2022fnb,
    author = "Billo, M. and Frau, M. and Lerda, A. and Pini, A. and Vallarino, P.",
    title = "{Localization vs holography in 4d$ \mathcal{N} $ = 2 quiver theories}",
    eprint = "2207.08846",
    archivePrefix = "arXiv",
    primaryClass = "hep-th",
    doi = "10.1007/JHEP10(2022)020",
    journal = "JHEP",
    volume = "10",
    pages = "020",
    year = "2022"
}

@article{BarredoMartinez:2026wzn,
    author = "Barredo Mart{\'\i}nez, Carlos",
    title = "{On quantum corrections to semiclassical strings on AdS$_{5}$ {\texttimes} S$^{5}$/{\ensuremath{\mathbb{Z}}}$_{L}$ orbifold backgrounds}",
    eprint = "2607.27327",
    archivePrefix = "arXiv",
    primaryClass = "hep-th",
    reportNumber = "Imperial-TP-2026-CBM-01",
    doi = "10.1007/JHEP09(2026)237",
    journal = "JHEP",
    volume = "09",
    pages = "237",
    year = "2026"
}

@article{Gautason:2023igo,
    author = "Gautason, Fridrik Freyr and Puletti, Valentina Giangreco M. and van Muiden, Jesse",
    title = "{Quantized strings and instantons in holography}",
    eprint = "2304.12340",
    archivePrefix = "arXiv",
    primaryClass = "hep-th",
    doi = "10.1007/JHEP08(2023)218",
    journal = "JHEP",
    volume = "08",
    pages = "218",
    year = "2023"
}

@article{Metsaev:1998it,
    author = "Metsaev, R. R. and Tseytlin, Arkady A.",
    title = "{Type IIB superstring action in AdS(5) x S**5 background}",
    eprint = "hep-th/9805028",
    archivePrefix = "arXiv",
    reportNumber = "FIAN-TD-98-21, IMPERIAL-TP-97-98-44, NSF-ITP-98-055",
    doi = "10.1016/S0550-3213(98)00570-7",
    journal = "Nucl. Phys. B",
    volume = "533",
    pages = "109--126",
    year = "1998"
}

@article{Metsaev:2002re,
    author = "Metsaev, R. R. and Tseytlin, Arkady A.",
    title = "{Exactly solvable model of superstring in Ramond-Ramond plane wave background}",
    eprint = "hep-th/0202109",
    archivePrefix = "arXiv",
    reportNumber = "FIAN-TD-02-04",
    doi = "10.1103/PhysRevD.65.126004",
    journal = "Phys. Rev. D",
    volume = "65",
    pages = "126004",
    year = "2002"
}

@article{Drukker:2000ep,
    author = "Drukker, Nadav and Gross, David J. and Tseytlin, Arkady A.",
    title = "{Green-Schwarz string in AdS(5) x S**5: Semiclassical partition function}",
    eprint = "hep-th/0001204",
    archivePrefix = "arXiv",
    reportNumber = "NSF-ITP-99-146, OHSTPY-HEP-T-99-029",
    doi = "10.1088/1126-6708/2000/04/021",
    journal = "JHEP",
    volume = "04",
    pages = "021",
    year = "2000"
}

@article{Drukker:2006ga,
    author = "Drukker, Nadav",
    title = "{1/4 BPS circular loops, unstable world-sheet instantons and the matrix model}",
    eprint = "hep-th/0605151",
    archivePrefix = "arXiv",
    doi = "10.1088/1126-6708/2006/09/004",
    journal = "JHEP",
    volume = "09",
    pages = "004",
    year = "2006"
}

@article{Dixon:1986qv,
    author = "Dixon, Lance J. and Friedan, Daniel and Martinec, Emil J. and Shenker, Stephen H.",
    title = "{The Conformal Field Theory of Orbifolds}",
    reportNumber = "EFI-86-42-CHICAGO",
    doi = "10.1016/0550-3213(87)90676-6",
    journal = "Nucl. Phys. B",
    volume = "282",
    pages = "13--73",
    year = "1987"
}

@article{Sharpe_2002,
   title={String orbifolds and quotient stacks},
   volume={627},
   ISSN={0550-3213},
   url={http://dx.doi.org/10.1016/S0550-3213(02)00039-1},
   DOI={10.1016/s0550-3213(02)00039-1},
   number={3},
   journal={Nuclear Physics B},
   publisher={Elsevier BV},
   author={Sharpe, Eric},
   year={2002},
   month=Apr, pages={445–505} }

@article{Medina-Rincon:2018wjs,
    author = "Medina-Rincon, Daniel and Tseytlin, Arkady A. and Zarembo, Konstantin",
    title = "{Precision matching of circular Wilson loops and strings in AdS$_{5}$ {\texttimes} S$^{5}$}",
    eprint = "1804.08925",
    archivePrefix = "arXiv",
    primaryClass = "hep-th",
    reportNumber = "Imperial-TP-AT-2018-03, NORDITA-2018-033, UUITP-15/18, IMPERIAL-TP-AT-2018-03, UUITP-15-18",
    doi = "10.1007/JHEP05(2018)199",
    journal = "JHEP",
    volume = "05",
    pages = "199",
    year = "2018"
}

@article{Giombi:2020mhz,
    author = "Giombi, Simone and Tseytlin, Arkady A.",
    title = "{Strong coupling expansion of circular Wilson loops and string theories in AdS$_5 \times {\rm S}^5$ and AdS$_4 \times {\rm CP}^3$}",
    eprint = "2007.08512",
    archivePrefix = "arXiv",
    primaryClass = "hep-th",
    reportNumber = "Imperial-TP-AT-2020-05",
    doi = "10.1007/JHEP10(2020)130",
    journal = "JHEP",
    volume = "10",
    pages = "130",
    year = "2020"
}

@article{Gukov:1998kk,
    author = "Gukov, Sergei",
    title = "{Comments on N=2 AdS orbifolds}",
    eprint = "hep-th/9806180",
    archivePrefix = "arXiv",
    reportNumber = "PUPT-1800, ITEP-TH-33-98, LANDAU-98-TMP-2",
    doi = "10.1016/S0370-2693(98)01005-3",
    journal = "Phys. Lett. B",
    volume = "439",
    pages = "23--28",
    year = "1998"
}

@article{Oz:1998hr,
    author = "Oz, Yaron and Terning, John",
    title = "{Orbifolds of AdS(5) x S**5 and 4-d conformal field theories}",
    eprint = "hep-th/9803167",
    archivePrefix = "arXiv",
    reportNumber = "LBL-41562, LBNL-41562, UCB-PTH-98-16",
    doi = "10.1016/S0550-3213(98)00454-4",
    journal = "Nucl. Phys. B",
    volume = "532",
    pages = "163--180",
    year = "1998"
}

@article{Kachru:1998ys,
    author = "Kachru, Shamit and Silverstein, Eva",
    title = "{4-D conformal theories and strings on orbifolds}",
    eprint = "hep-th/9802183",
    archivePrefix = "arXiv",
    reportNumber = "SLAC-PUB-7756, LBL-41440, LBNL-41440, UCB-PTH-98-12",
    doi = "10.1103/PhysRevLett.80.4855",
    journal = "Phys. Rev. Lett.",
    volume = "80",
    pages = "4855--4858",
    year = "1998"
}

@article{Freedman:1998tz,
    author = "Freedman, Daniel Z. and Mathur, Samir D. and Matusis, Alec and Rastelli, Leonardo",
    title = "{Correlation functions in the CFT(d) / AdS(d+1) correspondence}",
    eprint = "hep-th/9804058",
    archivePrefix = "arXiv",
    reportNumber = "MIT-CTP-2727",
    doi = "10.1016/S0550-3213(99)00053-X",
    journal = "Nucl. Phys. B",
    volume = "546",
    pages = "96--118",
    year = "1999"
}

@article{Tseytlin:2026dhy,
    author = "Tseytlin, Arkady A.",
    title = "{M2 brane S3/Zk instanton partition function in AdS4{\texttimes}S7/Zk: Two-loop correction}",
    eprint = "2609.34777",
    archivePrefix = "arXiv",
    primaryClass = "hep-th",
    reportNumber = "Imperial-TP-2026-AAT-03, Imperial--TP--2026--AAT--03",
    doi = "10.1103/82sh-zqb9",
    journal = "Phys. Rev. D",
    volume = "114",
    number = "10",
    pages = "106027",
    year = "2026"
}

@article{Aspinwall:1994ev,
    author = "Aspinwall, Paul S.",
    editor = "Greene, B. and Yau, Shing-Tung",
    title = "{Resolution of orbifold singularities in string theory}",
    eprint = "hep-th/9403123",
    archivePrefix = "arXiv",
    reportNumber = "IASSNS-HEP-94-9",
    journal = "AMS/IP Stud. Adv. Math.",
    volume = "1",
    pages = "355--379",
    year = "1996"
}

@article{Zarembo:2020tpf,
    author = "Zarembo, K.",
    title = "{Quiver CFT at strong coupling}",
    eprint = "2003.00993",
    archivePrefix = "arXiv",
    primaryClass = "hep-th",
    reportNumber = "NORDITA 2020-022",
    doi = "10.1007/JHEP06(2020)055",
    journal = "JHEP",
    volume = "06",
    pages = "055",
    year = "2020"
}

@book{Green:1987sp,
    author = "Green, Michael B. and Schwarz, J. H. and Witten, Edward",
    title = "{Superstring Theory Vol. 1: Introduction}",
    isbn = "978-0-521-35752-4",
    series = "Cambridge Monographs on Mathematical Physics",
    month = "7",
    year = "1988"
}

@article{Hamidi:1986vh,
    author = "Hamidi, Shahram and Vafa, Cumrun",
    title = "{Interactions on Orbifolds}",
    reportNumber = "HUTP-86-A041, CALT-68-1349",
    doi = "10.1016/0550-3213(87)90006-X",
    journal = "Nucl. Phys. B",
    volume = "279",
    pages = "465--513",
    year = "1987"
}

@article{Beccaria:2023kbl,
    author = "Beccaria, M. and Korchemsky, G. P. and Tseytlin, A. A.",
    title = "{Non-planar corrections in orbifold/orientifold $ \mathcal{N} $ = 2 superconformal theories from localization}",
    eprint = "2303.16305",
    archivePrefix = "arXiv",
    primaryClass = "hep-th",
    reportNumber = "IPhT-T23/015, Imperial-TP-AT-2023-01",
    doi = "10.1007/JHEP05(2023)165",
    journal = "JHEP",
    volume = "05",
    pages = "165",
    year = "2023"
}

@article{Beccaria:2021ism,
    author = "Beccaria, Matteo and Dunne, Gerald V. and Tseytlin, Arkady A.",
    title = "{Strong coupling expansion of free energy and BPS Wilson loop in $ \mathcal{N} $ = 2 superconformal models with fundamental hypermultiplets}",
    eprint = "2105.14729",
    archivePrefix = "arXiv",
    primaryClass = "hep-th",
    reportNumber = "Imperial-TP-AT-2021-03",
    doi = "10.1007/JHEP08(2021)102",
    journal = "JHEP",
    volume = "08",
    pages = "102",
    year = "2021"
}

@article{Maldacena:1997re,
    author = "Maldacena, Juan Martin",
    title = "{The Large $N$ limit of superconformal field theories and supergravity}",
    eprint = "hep-th/9711200",
    archivePrefix = "arXiv",
    reportNumber = "HUTP-97-A097, HUTP-98-A097",
    doi = "10.4310/ATMP.1998.v2.n2.a1",
    journal = "Adv. Theor. Math. Phys.",
    volume = "2",
    pages = "231--252",
    year = "1998"
}

@article{Witten:1998qj,
    author = "Witten, Edward",
    title = "{Anti de Sitter space and holography}",
    eprint = "hep-th/9802150",
    archivePrefix = "arXiv",
    reportNumber = "IASSNS-HEP-98-15",
    doi = "10.4310/ATMP.1998.v2.n2.a2",
    journal = "Adv. Theor. Math. Phys.",
    volume = "2",
    pages = "253--291",
    year = "1998"
}

@article{Lawrence:1998ja,
    author = "Lawrence, Albion E. and Nekrasov, Nikita and Vafa, Cumrun",
    title = "{On conformal field theories in four-dimensions}",
    eprint = "hep-th/9803015",
    archivePrefix = "arXiv",
    reportNumber = "HUTP-98-A015, ITEP-TH-15-98",
    doi = "10.1016/S0550-3213(98)00495-7",
    journal = "Nucl. Phys. B",
    volume = "533",
    pages = "199--209",
    year = "1998"
}

@article{Bershadsky:1998mb,
    author = "Bershadsky, Michael and Kakushadze, Zurab and Vafa, Cumrun",
    title = "{String expansion as large N expansion of gauge theories}",
    eprint = "hep-th/9803076",
    archivePrefix = "arXiv",
    reportNumber = "HUTP-98-A017, NUB-3170",
    doi = "10.1016/S0550-3213(98)00272-7",
    journal = "Nucl. Phys. B",
    volume = "523",
    pages = "59--72",
    year = "1998"
}

@article{Bershadsky:1998cb,
    author = "Bershadsky, Michael and Johansen, Andrei",
    title = "{Large N limit of orbifold field theories}",
    eprint = "hep-th/9803249",
    archivePrefix = "arXiv",
    reportNumber = "HUTP-98-A038",
    doi = "10.1016/S0550-3213(98)00526-4",
    journal = "Nucl. Phys. B",
    volume = "536",
    pages = "141--148",
    year = "1998"
}

@article{Klebanov:1998hh,
    author = "Klebanov, Igor R. and Witten, Edward",
    title = "{Superconformal field theory on three-branes at a Calabi-Yau singularity}",
    eprint = "hep-th/9807080",
    archivePrefix = "arXiv",
    reportNumber = "IASSNS-HEP-98-64, PUPT-1804",
    doi = "10.1016/S0550-3213(98)00654-3",
    journal = "Nucl. Phys. B",
    volume = "536",
    pages = "199--218",
    year = "1998"
}

@article{Klebanov:1999rd,
    author = "Klebanov, Igor R. and Nekrasov, Nikita A.",
    title = "{Gravity duals of fractional branes and logarithmic RG flow}",
    eprint = "hep-th/9911096",
    archivePrefix = "arXiv",
    reportNumber = "PUPT-1897, ITEP-TH-61-99",
    doi = "10.1016/S0550-3213(00)00016-X",
    journal = "Nucl. Phys. B",
    volume = "574",
    pages = "263--274",
    year = "2000"
}

@article{Pestun:2007rz,
    author = "Pestun, Vasily",
    title = "{Localization of gauge theory on a four-sphere and supersymmetric Wilson loops}",
    eprint = "0712.2824",
    archivePrefix = "arXiv",
    primaryClass = "hep-th",
    reportNumber = "ITEP-TH-41-07, PUTP-2248",
    doi = "10.1007/s00220-012-1485-0",
    journal = "Commun. Math. Phys.",
    volume = "313",
    pages = "71--129",
    year = "2012"
}

@article{Pini:2017ouj,
    author = "Pini, Alessandro and Rodriguez-Gomez, Diego and Russo, Jorge G.",
    title = "{Large $N$ correlation functions $ \mathcal{N}=$ 2 superconformal quivers}",
    eprint = "1701.02315",
    archivePrefix = "arXiv",
    primaryClass = "hep-th",
    doi = "10.1007/JHEP08(2017)066",
    journal = "JHEP",
    volume = "08",
    pages = "066",
    year = "2017"
}

@article{Billo:2021rdb,
    author = "Billo, M. and Frau, M. and Galvagno, F. and Lerda, A. and Pini, A.",
    title = "{Strong-coupling results for $ \mathcal{N} $ = 2 superconformal quivers and holography}",
    eprint = "2109.00559",
    archivePrefix = "arXiv",
    primaryClass = "hep-th",
    doi = "10.1007/JHEP10(2021)161",
    journal = "JHEP",
    volume = "10",
    pages = "161",
    year = "2021"
}

@article{Beccaria:2021hvt,
    author = "Beccaria, M. and Bill{\`o}, M. and Frau, M. and Lerda, A. and Pini, A.",
    title = "{Exact results in a $ \mathcal{N} $ = 2 superconformal gauge theory at strong coupling}",
    eprint = "2105.15113",
    archivePrefix = "arXiv",
    primaryClass = "hep-th",
    doi = "10.1007/JHEP07(2021)185",
    journal = "JHEP",
    volume = "07",
    pages = "185",
    year = "2021"
}

@article{Billo:2022lrv,
    author = "Billo, M. and Frau, M. and Lerda, A. and Pini, A. and Vallarino, P.",
    title = "{Strong coupling expansions in $ \mathcal{N} $ = 2 quiver gauge theories}",
    eprint = "2211.11795",
    archivePrefix = "arXiv",
    primaryClass = "hep-th",
    doi = "10.1007/JHEP01(2023)119",
    journal = "JHEP",
    volume = "01",
    pages = "119",
    year = "2023"
}

@article{Russo:2012ay,
    author = "Russo, J. G. and Zarembo, K.",
    title = "{Large N Limit of N=2 SU(N) Gauge Theories from Localization}",
    eprint = "1207.3806",
    archivePrefix = "arXiv",
    primaryClass = "hep-th",
    reportNumber = "NORDITA-2012-57, UUITP-20-12",
    doi = "10.1007/JHEP10(2012)082",
    journal = "JHEP",
    volume = "10",
    pages = "082",
    year = "2012"
}

@article{Dixon:1985jw,
    author = "Dixon, Lance J. and Harvey, Jeffrey A. and Vafa, C. and Witten, Edward",
    editor = "Schellekens, B.",
    title = "{Strings on Orbifolds}",
    reportNumber = "PRINT-85-0616 (PRINCETON)",
    doi = "10.1016/0550-3213(85)90593-0",
    journal = "Nucl. Phys. B",
    volume = "261",
    pages = "678--686",
    year = "1985"
}

@article{Dixon:1986jc,
    author = "Dixon, Lance J. and Harvey, Jeffrey A. and Vafa, C. and Witten, Edward",
    title = "{Strings on Orbifolds. 2.}",
    reportNumber = "PRINT-86-0246 (PRINCETON)",
    doi = "10.1016/0550-3213(86)90287-7",
    journal = "Nucl. Phys. B",
    volume = "274",
    pages = "285--314",
    year = "1986"
}

@article{Buchbinder:2011jr,
    author = "Buchbinder, E. I. and Tseytlin, A. A.",
    title = "{Semiclassical correlators of three states with large $S^5$ charges in string theory in $AdS_5 \times S^5$}",
    eprint = "1110.5621",
    archivePrefix = "arXiv",
    primaryClass = "hep-th",
    doi = "10.1103/PhysRevD.85.026001",
    journal = "Phys. Rev. D",
    volume = "85",
    pages = "026001",
    year = "2012"
}

@article{Gubser:1998bc,
    author = "Gubser, S. S. and Klebanov, Igor R. and Polyakov, Alexander M.",
    title = "{Gauge theory correlators from noncritical string theory}",
    eprint = "hep-th/9802109",
    archivePrefix = "arXiv",
    reportNumber = "PUPT-1767",
    doi = "10.1016/S0370-2693(98)00377-3",
    journal = "Phys. Lett. B",
    volume = "428",
    pages = "105--114",
    year = "1998"
}

@inproceedings{DHoker:2002nbb,
    author = "D'Hoker, Eric and Freedman, Daniel Z.",
    title = "{Supersymmetric gauge theories and the AdS / CFT correspondence}",
    booktitle = "{Theoretical Advanced Study Institute in Elementary Particle Physics (TASI 2001): Strings, Branes and EXTRA Dimensions}",
    eprint = "hep-th/0201253",
    archivePrefix = "arXiv",
    reportNumber = "UCLA-02-TEP-3, MIT-CTP-3242",
    pages = "3--158",
    month = "1",
    year = "2002"
}

@article{Erbin:2019uiz,
    author = "Erbin, Harold and Maldacena, Juan and Skliros, Dimitri",
    title = "{Two-Point String Amplitudes}",
    eprint = "1906.06051",
    archivePrefix = "arXiv",
    primaryClass = "hep-th",
    doi = "10.1007/JHEP07(2019)139",
    journal = "JHEP",
    volume = "07",
    pages = "139",
    year = "2019"
}

@article{Eguchi:1978gw,
    author = "Eguchi, Tohru and Hanson, Andrew J.",
    title = "{Selfdual Solutions to Euclidean Gravity}",
    reportNumber = "SLAC-PUB-2213, LBL-8265",
    doi = "10.1016/0003-4916(79)90282-3",
    journal = "Annals Phys.",
    volume = "120",
    pages = "82",
    year = "1979"
}

@article{Eguchi:1978xp,
    author = "Eguchi, Tohru and Hanson, Andrew J.",
    title = "{Asymptotically Flat Selfdual Solutions to Euclidean Gravity}",
    reportNumber = "SLAC-PUB-2087, LBL-7273",
    doi = "10.1016/0370-2693(78)90566-X",
    journal = "Phys. Lett. B",
    volume = "74",
    pages = "249--251",
    year = "1978"
}

@article{Douglas:1996sw,
    author = "Douglas, Michael R. and Moore, Gregory W.",
    title = "{D-branes, quivers, and ALE instantons}",
    eprint = "hep-th/9603167",
    archivePrefix = "arXiv",
    reportNumber = "RU-96-15, YCTP-P5-96",
    month = "3",
    year = "1996"
}

@article{Billo:2022gmq,
    author = "Bill{\`o}, Marco and Frau, Marialuisa and Lerda, Alberto and Pini, Alessandro and Vallarino, Paolo",
    title = "{Structure Constants in N=2 Superconformal Quiver Theories at Strong Coupling and Holography}",
    eprint = "2206.13582",
    archivePrefix = "arXiv",
    primaryClass = "hep-th",
    doi = "10.1103/PhysRevLett.129.031602",
    journal = "Phys. Rev. Lett.",
    volume = "129",
    number = "3",
    pages = "031602",
    year = "2022"
}

@article{Beccaria:2023ujc,
    author = "Beccaria, Matteo and Giombi, Simone and Tseytlin, Arkady A.",
    title = "{Instanton contributions to the ABJM free energy from quantum M2 branes}",
    eprint = "2307.14112",
    archivePrefix = "arXiv",
    primaryClass = "hep-th",
    reportNumber = "PUPT-2645, Imperial-TP-AT-2023-04",
    doi = "10.1007/JHEP10(2023)029",
    journal = "JHEP",
    volume = "10",
    pages = "029",
    year = "2023"
}

@article{Giombi:2023vzu,
    author = "Giombi, Simone and Tseytlin, Arkady A.",
    title = "{Wilson Loops at Large N and the Quantum M2-Brane}",
    eprint = "2303.15207",
    archivePrefix = "arXiv",
    primaryClass = "hep-th",
    reportNumber = "PUPT-2639, Imperial-TP-AT-2023-02",
    doi = "10.1103/PhysRevLett.130.201601",
    journal = "Phys. Rev. Lett.",
    volume = "130",
    number = "20",
    pages = "201601",
    year = "2023"
}

@article{Beccaria:2026zjj,
    author = "Beccaria, M. and Kurlyand, S. A. and Tseytlin, A. A. and van Muiden, J.",
    title = "{M2 brane in AdS4{\texttimes}S7/Zk: 2-loop correction to 12-BPS Wilson loop vs localization in ABJM theory}",
    eprint = "2609.14497",
    archivePrefix = "arXiv",
    primaryClass = "hep-th",
    reportNumber = "Imperial-TP-2026-SK-02",
    doi = "10.1016/j.nuclphysb.2026.117723",
    journal = "Nucl. Phys. B",
    volume = "1034",
    pages = "117723",
    year = "2027"
}

@article{lePlat:2026bvt,
    author = "le Plat, Dennis and Skrzypek, Torben",
    title = "{Circling in on correlation functions in $\mathcal{N}=2$ orbifold theories}",
    eprint = "2610.28733",
    archivePrefix = "arXiv",
    primaryClass = "hep-th",
    reportNumber = "DESY-26-140",
    month = "10",
    year = "2026"
}

@article{Ferrando:2025qkr,
    author = {Ferrando, Gwena{\"e}l and Komatsu, Shota and Lefundes, Gabriel and Serban, Didina},
    title = "{Exact three-point functions in $ \mathcal{N} $ = 2 superconformal field theories: integrability vs. localization}",
    eprint = "2503.07295",
    archivePrefix = "arXiv",
    primaryClass = "hep-th",
    reportNumber = "BONN-TH-2025-09",
    doi = "10.1007/JHEP05(2026)289",
    journal = "JHEP",
    volume = "05",
    pages = "289",
    year = "2026"
}

@article{Wang:2026ziv,
    author = "Wang, Zihan",
    title = "{M2-brane $S^3/\mathbb Z_k$ instantons in mass deformed ABJM}",
    eprint = "2612.15410",
    archivePrefix = "arXiv",
    primaryClass = "hep-th",
    month = "12",
    year = "2026"
}

@article{Ideguchi:2004wm,
    author = "Ideguchi, Kota",
    title = "{Semiclassical strings on AdS(5) x S(5)/Z(M) and operators in orbifold field theories}",
    eprint = "hep-th/0408014",
    archivePrefix = "arXiv",
    reportNumber = "UT-04-21",
    doi = "10.1088/1126-6708/2004/09/008",
    journal = "JHEP",
    volume = "09",
    pages = "008",
    year = "2004"
}

@article{Gadde:2009dj,
    author = "Gadde, Abhijit and Pomoni, Elli and Rastelli, Leonardo",
    title = "{The Veneziano Limit of N = 2 Superconformal QCD: Towards the String Dual of N = 2 SU(N(c)) SYM with N(f) = 2 N(c)}",
    eprint = "0912.4918",
    archivePrefix = "arXiv",
    primaryClass = "hep-th",
    reportNumber = "YITP-SB-09-48",
    month = "12",
    year = "2009"
}

@article{Ouyang:2020hwd,
    author = "Ouyang, Hao",
    title = "{Wilson loops in circular quiver SCFTs at strong coupling}",
    eprint = "2011.03531",
    archivePrefix = "arXiv",
    primaryClass = "hep-th",
    reportNumber = "NORDITA 2020-101",
    doi = "10.1007/JHEP02(2021)178",
    journal = "JHEP",
    volume = "02",
    pages = "178",
    year = "2021"
}

@article{Skliros:2019bqr,
    author = {Skliros, Dimitri and L{\"u}st, Dieter},
    title = "{Handle operators in string theory}",
    eprint = "1912.01055",
    archivePrefix = "arXiv",
    primaryClass = "hep-th",
    doi = "10.1016/j.physrep.2020.10.002",
    journal = "Phys. Rept.",
    volume = "897",
    pages = "1--180",
    year = "2021"
}

@article{Tseytlin:2026jcm,
    author = "Tseytlin, Arkady A.",
    title = "{Genus-one mass shift of heavy type IIA string states from quantum M2 brane}",
    eprint = "2612.09610",
    archivePrefix = "arXiv",
    primaryClass = "hep-th",
    reportNumber = "Imperial-TP-2026-AAT-05",
    month = "12",
    year = "2026"
}

@article{Ooguri:1987pk,
    author = "Ooguri, H. and Sakai, N.",
    title = "{String Loop Corrections From Fusion of Handles and Vertex Operators}",
    reportNumber = "TIT/HEP-117, UT-512-TOKYO",
    doi = "10.1016/0370-2693(87)90351-0",
    journal = "Phys. Lett. B",
    volume = "197",
    pages = "109--114",
    year = "1987"
}

@article{Beccaria:2021ksw,
    author = "Beccaria, Matteo and Tseytlin, Arkady A.",
    title = "{$1/N$ expansion of circular Wilson loop in $\mathcal N=2$ superconformal $SU(N)\times SU(N)$ quiver}",
    eprint = "2102.07696",
    archivePrefix = "arXiv",
    primaryClass = "hep-th",
    reportNumber = "Imperial-TP-AT-2021-01",
    doi = "10.1007/JHEP04(2021)265",
    journal = "JHEP",
    volume = "04",
    pages = "265",
    year = "2021",
    note = "[Erratum: JHEP 01, 115 (2022)]"
}

@article{Rey:2010ry,
    author = "Rey, Soo-Jong and Suyama, Takao",
    title = "{Exact Results and Holography of Wilson Loops in N=2 Superconformal (Quiver) Gauge Theories}",
    eprint = "1001.0016",
    archivePrefix = "arXiv",
    primaryClass = "hep-th",
    doi = "10.1007/JHEP01(2011)136",
    journal = "JHEP",
    volume = "01",
    pages = "136",
    year = "2011"
}

@article{Drukker:2000rr,
    author = "Drukker, Nadav and Gross, David J.",
    title = "{An Exact prediction of N=4 SUSYM theory for string theory}",
    eprint = "hep-th/0010274",
    archivePrefix = "arXiv",
    reportNumber = "USC-00-05, CITUSC-00-057, NSF-ITP-00-119",
    doi = "10.1063/1.1372177",
    journal = "J. Math. Phys.",
    volume = "42",
    pages = "2896--2914",
    year = "2001"
}

@article{Beisert:2005he,
    author = "Beisert, N. and Roiban, R.",
    title = "{The Bethe ansatz for Z(S) orbifolds of N=4 super Yang-Mills theory}",
    eprint = "hep-th/0510209",
    archivePrefix = "arXiv",
    reportNumber = "PUTP-2179, KITP-NSF-05-88",
    doi = "10.1088/1126-6708/2005/11/037",
    journal = "JHEP",
    volume = "11",
    pages = "037",
    year = "2005"
}

@article{lePlat:2026ndd,
    author = "le Plat, Dennis and Skrzypek, Torben",
    title = "{Twisted Correlators from Harmonic Superspace}",
    eprint = "2610.28722",
    archivePrefix = "arXiv",
    primaryClass = "hep-th",
    reportNumber = "DESY-26-139",
    month = "10",
    year = "2026"
}

@article{Bercini:2026sqs,
    author = "Bercini, Carlos and Bozkurt, Deniz and Komatsu, Shota and Lefundes, Gabriel and Pomoni, Elli",
    title = "{Supersymmetric Observables in All $\mathcal{N}=2$ Superconformal Quivers at All Couplings}",
    eprint = "2612.41340",
    archivePrefix = "arXiv",
    primaryClass = "hep-th",
    month = "12",
    year = "2026"
}
\end{document}